\documentclass[]{aastex701-1}

\usepackage{txfonts}
\usepackage{graphicx}
\usepackage{color}
\usepackage{rotating}
\newcommand{\Rsun}{$R_\odot$}

\definecolor{dg}{rgb}{0.0, 0.5, 0.0}
\definecolor{applegreen}{rgb}{0.55, 0.71, 0.0}
\definecolor{dr}{rgb}{0.75, 0.1, 0.0}
\definecolor{orange}{rgb}{0.9, 0.5, 0.0}
\definecolor{db}{rgb}{0.0, 0.3, 0.8}
\definecolor{olive}{rgb}{0.13, 0.6, 0.6}

\newcommand{\logt}{log$(T$\,[K]$)$}

\newcommand{\kps}{km\,s$^{-1}$}

\begin{document}

\title{Proba-3/ASPIICS Observations of an Erupting Prominence Undergoing Leg-Leg Reconnection \\ in the Middle Solar Corona}

\correspondingauthor{Jaroslav Dud\'{i}k}
\email{jaroslav.dudik@asu.cas.cz}

\author[0000-0003-1308-7427]{Jaroslav Dud\'{i}k}
\email{jaroslav.dudik@asu.cas.cz}
\affil{Astronomical Institute of the Czech Academy of Sciences, Fri\v{c}ova 298, 251 65 Ond\v{r}ejov, Czech Republic}

\author[0000-0003-2849-6282]{Sergei Shestov}
\email{sergei.shestov@oma.be}
\affil{Solar-Terrestrial Centre of Excellence -- SIDC, Royal Observatory of Belgium, 1180 Brussels, Belgium}
\affil{Centre Spatial de Li\`{e}ge, Université de Li\`{e}ge, Av. du Pr\'{e}-Aily B29, 4031 Angleur, Belgium}

\author[0000-0001-5810-1566]{Guillaume Aulanier}
\email{guillaume.aulanier@lpp.polytechnique.fr}
\affil{Sorbonne Université, Observatoire de Paris -- PSL, École Polytechnique, Institut Polytechnique de Paris, CNRS, Laboratoire de physique des plasmas (LPP), 4 Place Jussieu, F-75005, Paris, France}
\affil{Rosseland Centre for Solar Physics, University of Oslo, P.O. Box 1029, Blindern, N-0315, Oslo, Norway}

\author[0000-0003-3889-2609]{Stanislav Gun\'{a}r}
\email{stanislav.gunar@asu.cas.cz}
\affil{Astronomical Institute of the Czech Academy of Sciences, Fri\v{c}ova 298, 251 65 Ond\v{r}ejov, Czech Republic}

\author[0000-0001-5582-1170]{Binal D. Patel}
\email{binal.patel@oma.be}
\affil{Solar-Terrestrial Centre of Excellence -- SIDC, Royal Observatory of Belgium, 1180 Brussels, Belgium}

\author[0000-0001-5986-9948]{Pavol Schwartz}
\email{pavol.schwartz@asu.cas.cz}
\affil{Astronomical Institute of the Czech Academy of Sciences, Fri\v{c}ova 298, 251 65 Ond\v{r}ejov, Czech Republic}

\author[0000-0002-5778-2600]{Petr Heinzel}
\email{petr.heinzel@asu.cas.cz}
\affil{Astronomical Institute of the Czech Academy of Sciences, Fri\v{c}ova 298, 251 65 Ond\v{r}ejov, Czech Republic}
\affil{Center of Excellence - Solar and Stellar Activity, University of Wroclaw, Kopernika 11, 51-622 Wroclaw, Poland}

\author[0000-0001-8489-4037]{Sonja Jej\v{c}i\v{c}}
\email{sonja.jejcic@guest.arnes.si}
\affil{Faculty of Education, University of Ljubljana, Kardeljeva plo\v{s}\v{c}ad 16, 1000 Ljubljana, Slovenia}
\affil{Faculty of Mathematics and Physics, University of Ljubljana, Jadranska 19, 1000 Ljubljana, Slovenia}
\affil{Astronomical Institute of the Czech Academy of Sciences, Fri\v{c}ova 298, 251 65 Ond\v{r}ejov, Czech Republic}

\author[0000-0002-2542-9810]{Andrei N. Zhukov}
\email{Andrei.Zhukov@sidc.be}
\affil{Solar-Terrestrial Centre of Excellence -- SIDC, Royal Observatory of Belgium, 1180 Brussels, Belgium}
\affil{Skobeltsyn Institute of Nuclear Physics, Moscow State University, 119991 Moscow, Russia}

\author[0000-0003-4105-7364]{Marilena Mierla}
\email{marilena.mierla@oma.be}
\affil{Solar-Terrestrial Centre of Excellence -- SIDC, Royal Observatory of Belgium, 1180 Brussels, Belgium}
\affil{Institute of Geodynamics of the Romanian Academy, 020032 Bucharest, Romania}

\author[0009-0009-6774-7428]{Bram Bourgoignie}
\email{bram.bourgoignie@oma.be}
\affil{Solar-Terrestrial Centre of Excellence -- SIDC, Royal Observatory of Belgium, 1180 Brussels, Belgium}

\author[0000-0002-1230-2239]{Andreas Debrabandere}
\email{Andreas.Debrabandere@oma.be}
\affil{Solar-Terrestrial Centre of Excellence -- SIDC, Royal Observatory of Belgium, 1180 Brussels, Belgium}

\author[0000-0001-6353-5887]{Laurent Dolla}
\email{laurent.dolla@oma.be}
\affil{Solar-Terrestrial Centre of Excellence -- SIDC, Royal Observatory of Belgium, 1180 Brussels, Belgium}

\author[0000-0002-2789-816X]{Silvano Fineschi}
\email{silvano.fineschi@inaf.it}
\affil{National Institute for Astrophysics, Astrophysical Observatory of Torino, Pino Torinese, Torino, Italy}

\author[0000-0002-2104-2782]{Phillipe Lamy}
\email{philippe.lamy@latmos.ipsl.fr}
\affil{Laboratoire Atmosphères et Observations Spatiales, 11 Boulevard d’Alembert, 78280 Guyancourt, France}

\author[0000-0001-9921-0937]{Hardi Peter}
\email{peter@mps.mpg.de}
\affil{Max Planck Institute for Solar System Research, Justus-von-Liebig-Weg 3, 37077, Göttingen, Germany}
\affil{Institute for Solar Physics (KIS), Georges-Köhler-Allee 401A, 79110 Freiburg, Germany}

\author[0000-0002-3989-1619]{Pawel Rudawy}
\email{pawel.rudawy@uwr.edu.pl}
\affil{Astronomical Institute, University of Wrocław, Kopernika 11, 51-622 Wrocław, Poland}

\author[0000-0002-6017-7399]{Kanaris Tsinganos}
\email{tsingan@phys.uoa.gr}
\affil{National and Kapodistrian University of Athens, Panepistimiopolis, 157 84 Zografos Athens, Greece}

\author[0000-0003-0005-4757]{Shinichi Nagata}
\email{nagata.shinichi.8x@kyoto-u.ac.jp}
\affil{Hida Observatory, Kyoto Univ., Kurabashira, Kamitakara, Takayama, Gifu 506-1314, Japan}

\author[0009-0004-4110-388X]{Takako T. Ishii}
\email{ishii.takako.2e@kyoto-u.ac.jp}
\affil{Kwasan Observatory, Kitakazan-ohmine-cho, Yamashina-ku, Kyoto, 607-8471, Japan}




\begin{abstract}
We study Proba-3/ASPIICS (all three channels) and other multiwavelength observations of an erupting prominence undergoing leg-leg reconnection. The prominence first resembles a loop with crossed legs where the ASPIICS \ion{He}{1} D$_3$ line shows significantly more substructure compared to the EUV \ion{He}{2} 304\,\AA~observations. As the prominence erupts, its brightest parts are found at the inner rims of both legs near the point of their crossing. During this phase, SMART filtergrams in the H$\alpha$ line show converging motions of both legs. Subsequently, additional inner branches of the prominence appear above the crossing point. These are visible also in AIA 211\,\AA, which, together with Proba-3, show excess \ion{Fe}{14} emission, meaning that these structures have been heated. 
These observations are interpreted using an MHD model in terms of CME leg-leg reconnection, and are shown to match the so-called $RR-RF$ geometry, where two flux rope field lines $R$ reconnect with one another, resulting in a new flux rope field line and a flare loop $F$. The MHD model captures both the converging motion of the pre-reconnection prominence legs, as well as appearance of inner prominence branches. These inner branches correspond to post-reconnection multi-turn flux rope field lines winding around a weakly twisted flux rope core. Finally, STEREO-A observations show that the leg-leg reconnection persists well into the gradual phase, and that the vertically-stretched prominence legs, seen in \ion{Fe}{12}, can resemble coronal inflows. 
\end{abstract}


%
\section{Introduction}
\label{Sect:Intro}

Unlike the lower corona, the middle corona of the Sun \citep[roughly at 1.5--6\,$R_\odot$,][]{West23} is the least explored. Yet it is here that the coronal mass ejections \citep[CMEs, see, e.g.,][]{Webb12,Schmieder15,Howard23,Haddad25} undergo their early evolution. The 3D extensions to the Standard Solar Flare model (see \citealt{Aulanier12,Aulanier13}, \citealt{Aulanier19}, and \citealt{Dudik25}) predicted that the twisted magnetic flux rope $R$, the central element of the CMEs, undergoes reconnections, either with the surrounding arcades $A$ \citep[\textit{AR--RF} reconnection][]{Aulanier19,Dudik19,Chen19,Gou23,Joshi25}, or with itself (\textit{RR--RF} reconnection) \citep[][]{Aulanier19,Jiang21}, which corresponds to the earlier-identified leg-leg reconnection \citep{Gibson06} that is also present in kink-unstable flux ropes \citep{Karlicky10,Kliem10,Hassanin16}. Both \textit{AR--RF} and \textit{RR--RF} reconnections result in a new flux rope field line $R$ and a flare loop $F$. In case of the \textit{RR--RF} reconnection, the new flux rope field line is more highly twisted than either of its progenitors. As shown by \citet{Aulanier19}, this happens also if the original flux rope was only weakly twisted and hence did not kink. This means that the leg-leg reconnection should be a ubiquitous process operating across all eruptive events, regardless of their trigger. Meanwhile, the creation of a new flare loop originating from the flux rope means that a portion of the magnetic flux is removed from the flux rope \citep{Jiang21}. Thus, the \textit{RR--RF} reconnection can lead to a significant restructuring of the flux rope during its eruption. The predicted observable signatures of this process include convergence of the two flux rope legs, and after their reconnection in the current sheet, appearance of flare loops and new multi-turn flux rope field lines, both accompanied by plasma heating and/or particle acceleration.

Since erupting filaments and prominences trace out the central parts of the erupting flux rope, they represent a unique probe into its evolution. Although erupting prominences can get heated \citep[e.g.,][]{Filippov02,Joshi25}, there are only a few observations of both the \textit{RR--RF} reconnection, as well as prominences in the middle corona in general. 
In the low corona, \citet{Kotrc98} reported crossing legs of a H$\alpha$ filament, leading to a creation of a flare loop. Leg-leg reconnection in kink-unstable filaments was reported, for example, by \citet{Ji03} and \citet{Liu09}, where hard X-ray sources were identified at the point of the leg-leg interaction. In filament eruptions where no kink instability was identified, \citet{Dudik19} reported a single instance of \textit{RR--RF} reconnection. Contrary to that, \citet{Dudik22} reported that in another filament eruption, the process was pervasive and continuing to the gradual phase. Although the first two predicted signatures (leg-leg convergence and creation of flare loops) were observed by \citet{Dudik19} and \citet{Dudik22}, no signatures of the multi-turn flux rope field lines was ever unambiguously identified so far \citep[only an ascending blob was identified by][]{Dudik19}. Nevertheless, in the middle corona, \citet{Mierla22} observed an erupting prominence with crossing legs in 304\,\AA~up to about 5\,\Rsun, and containing concave-up features that are reminiscent of the lower portions of multi-turn flux rope field lines. The heating signatures within an extended erupting prominence are equally rare. \citet{Bemporad22}, \citet{Heinzel23}, and \citet{Jejcic26} detected white-light, Ly-$\alpha$, or \ion{He}{1} D$_3$ prominence emission at even larger heights, and derived presence of temperatures around 10$^5$\,K or higher 
\citet{Byrne14} and \citet{OHara19} both detected prominences up to about 2\,\Rsun, but highlighted difficulties with associating individual EUV features with the white-light ones. 

Recently, the Proba-3/ASPIICS coronagraph \citep{Zhukov26} enabled observations of erupting prominences in the low and middle corona. We demonstrate here that this creates new opportunities for detection of the signatures of the leg-leg reconnection. 

%
%
%
\begin{figure*}
    \centering     
    \includegraphics[width=6.61cm,viewport= 0 70 475 470,clip]{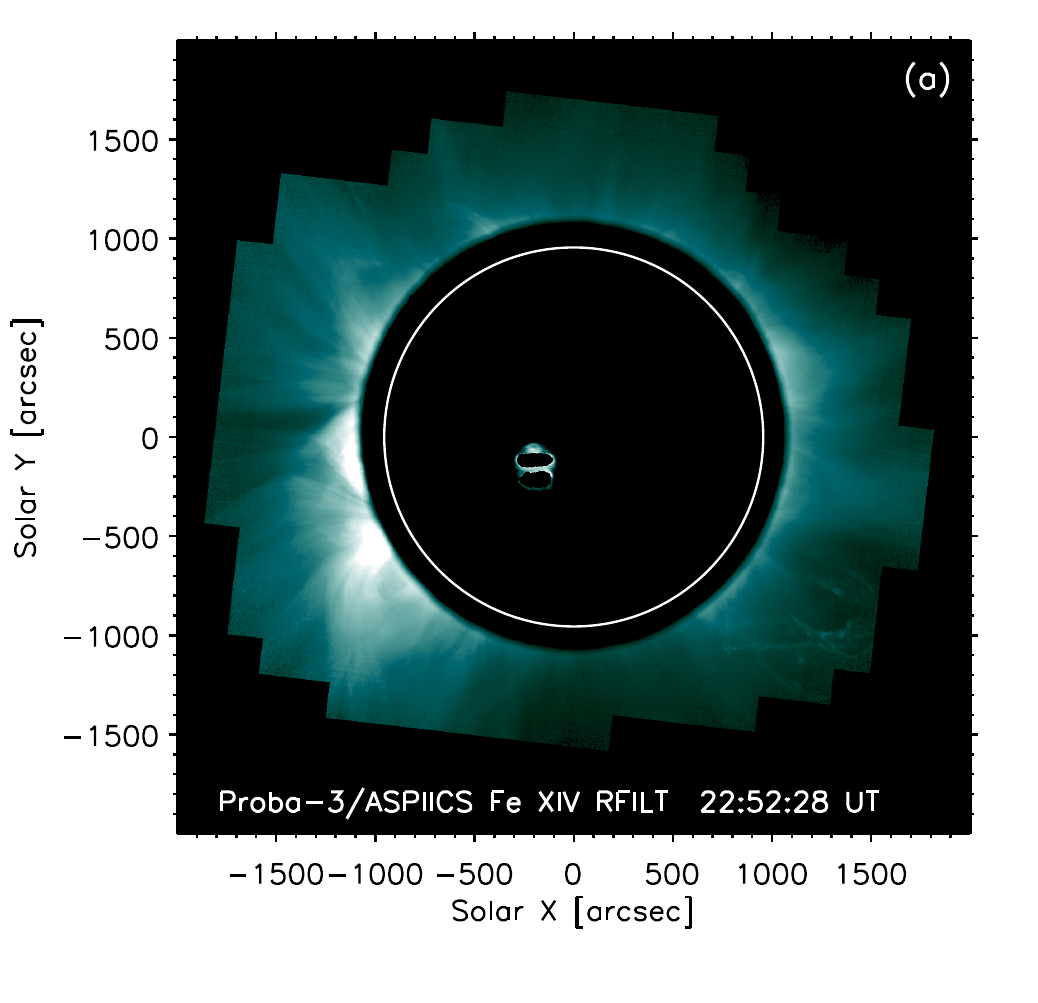}
    \includegraphics[width=5.50cm,viewport=80 70 475 470,clip]{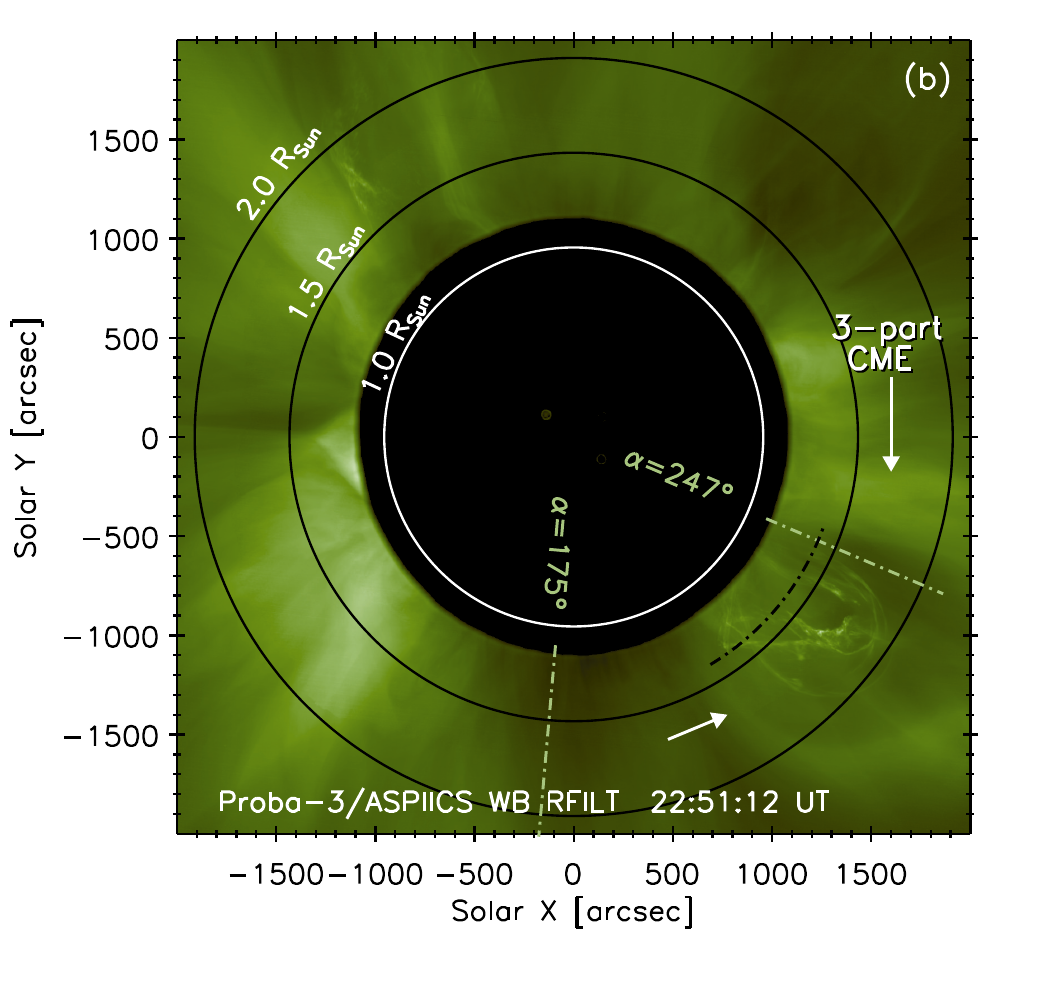}
    \includegraphics[width=5.50cm,viewport=80 70 475 470,clip]{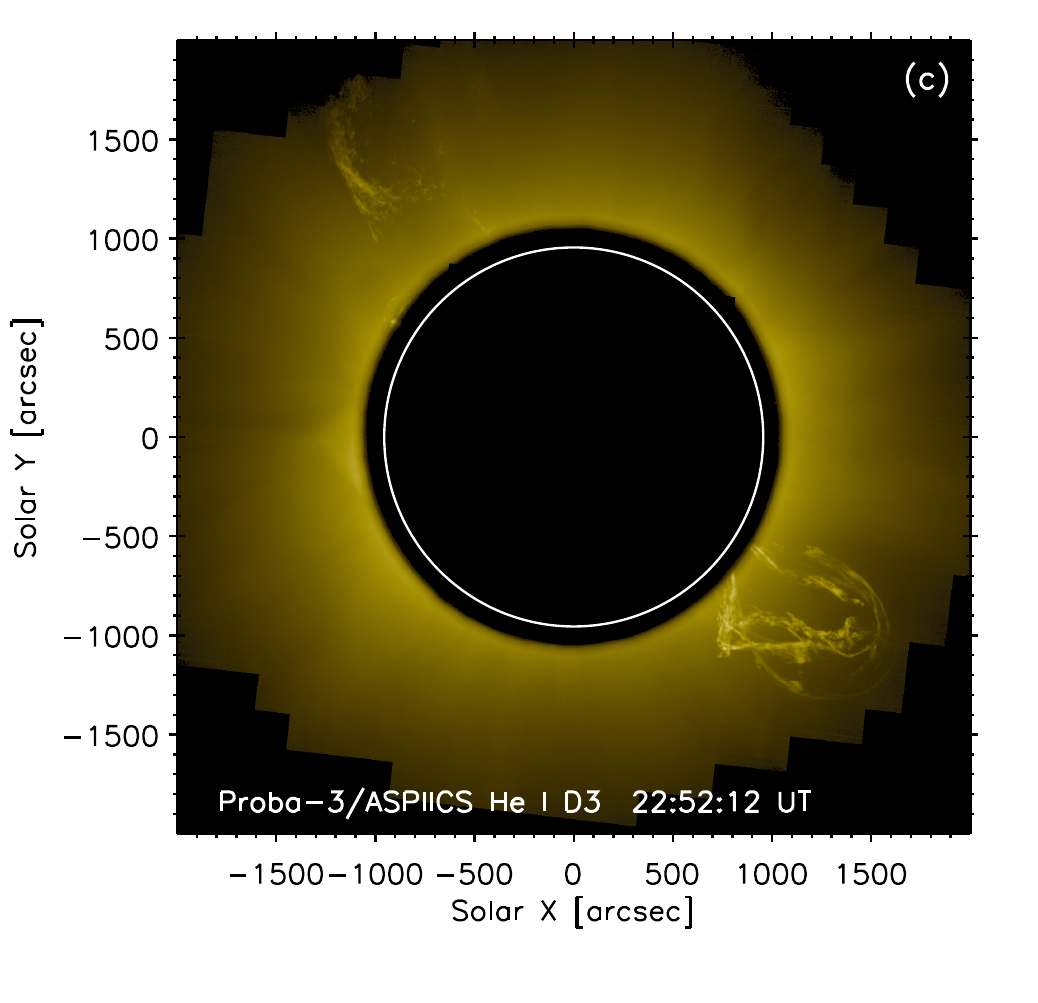}
    \includegraphics[width=6.61cm,viewport= 0 20 475 470,clip]{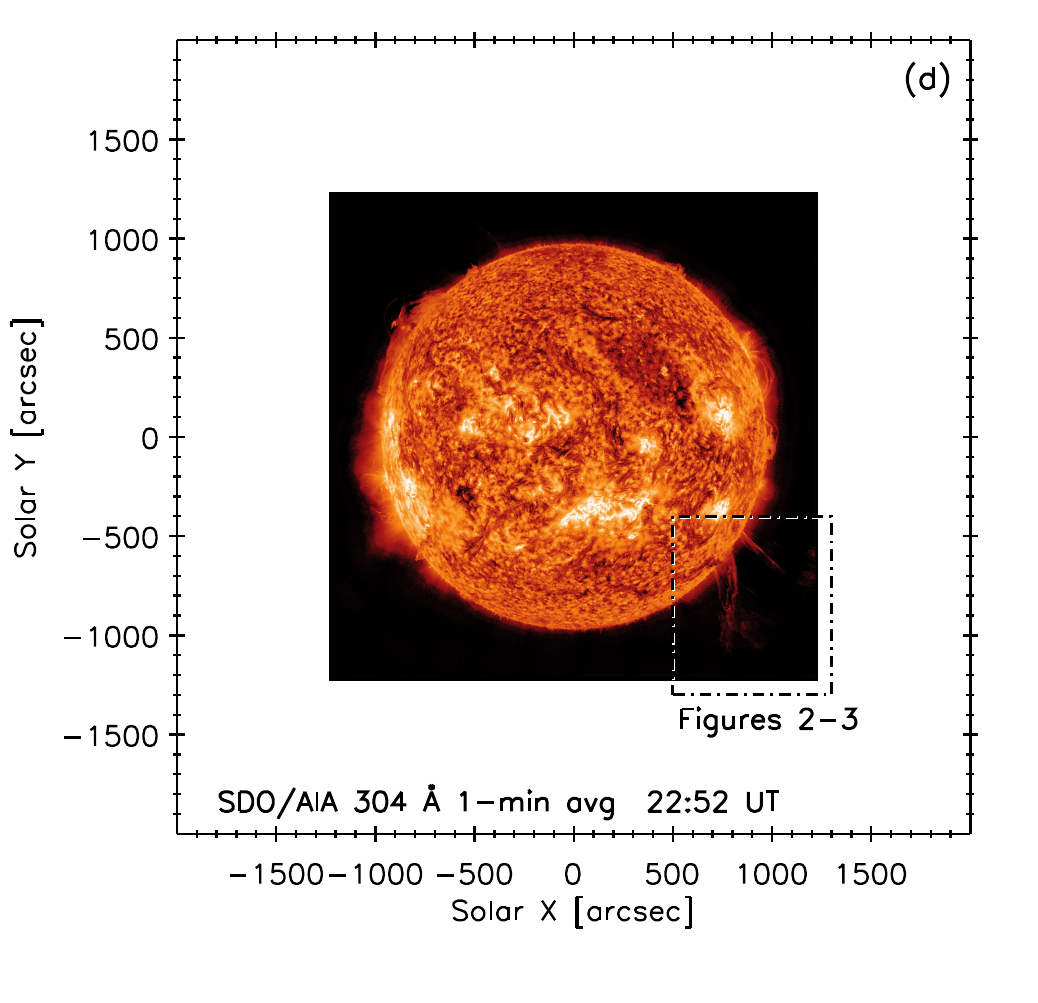}
    \includegraphics[width=5.50cm,viewport=80 20 475 470,clip]{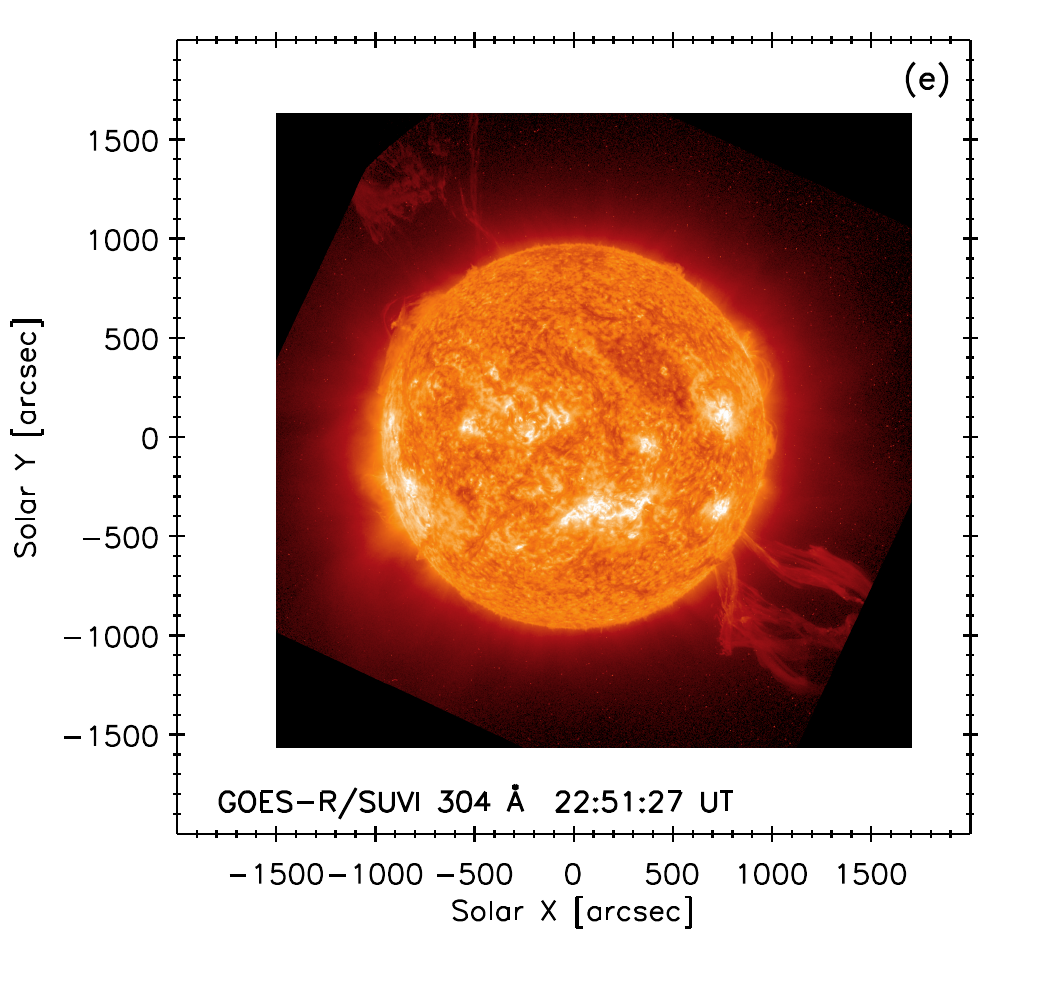}
    \includegraphics[width=5.50cm,viewport=80 20 475 470,clip]{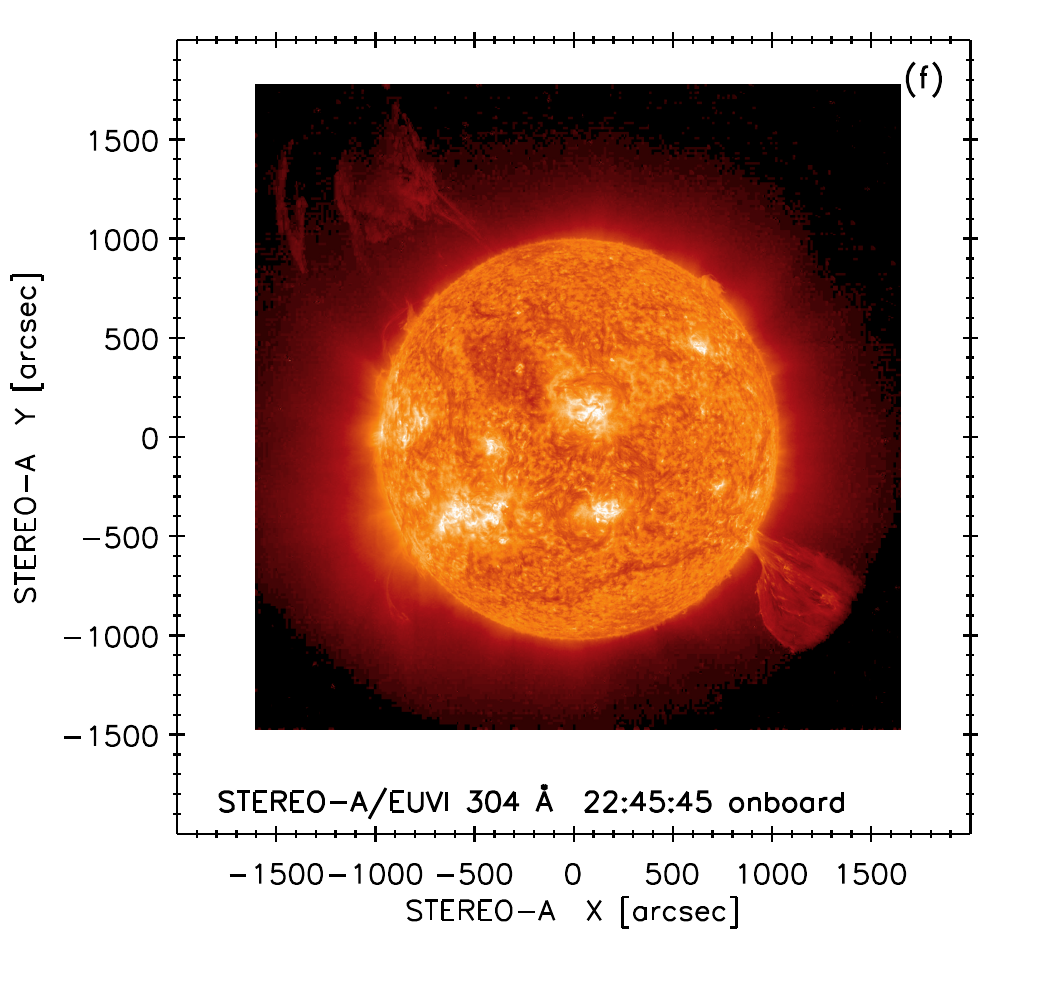}
    \includegraphics[width=6.15cm,viewport= 0  0 498 289,clip]{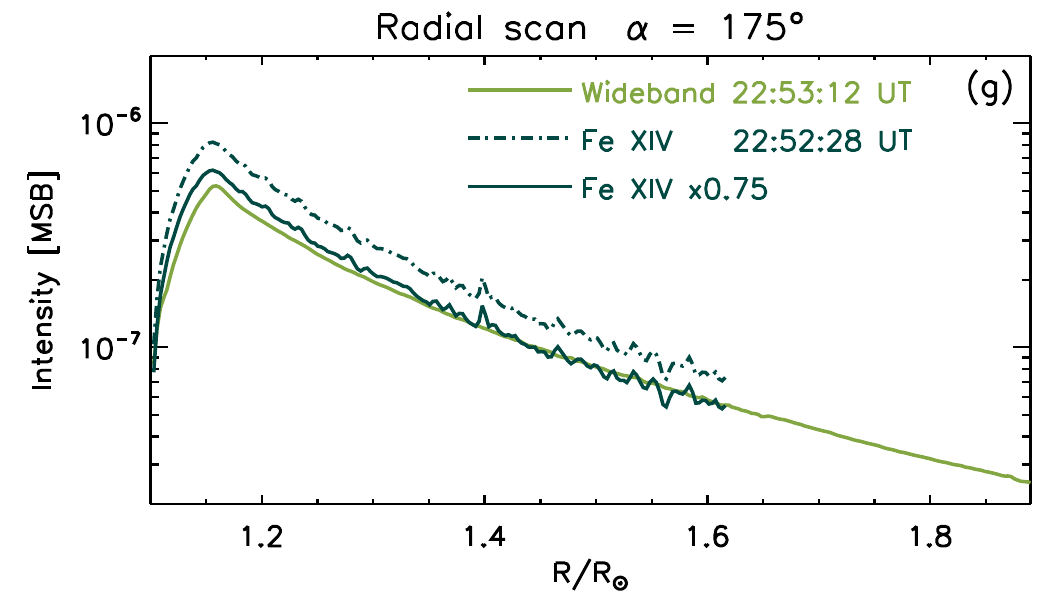}
    \includegraphics[width=5.28cm,viewport=70  0 498 289,clip]{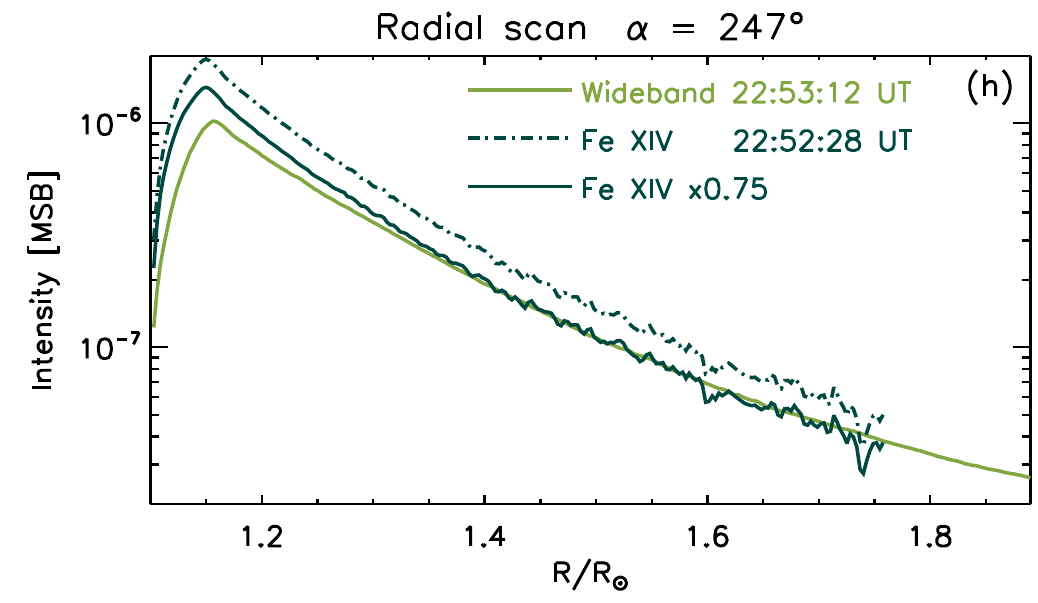}
    \includegraphics[width=6.17cm,viewport= 0  0 498 289,clip]{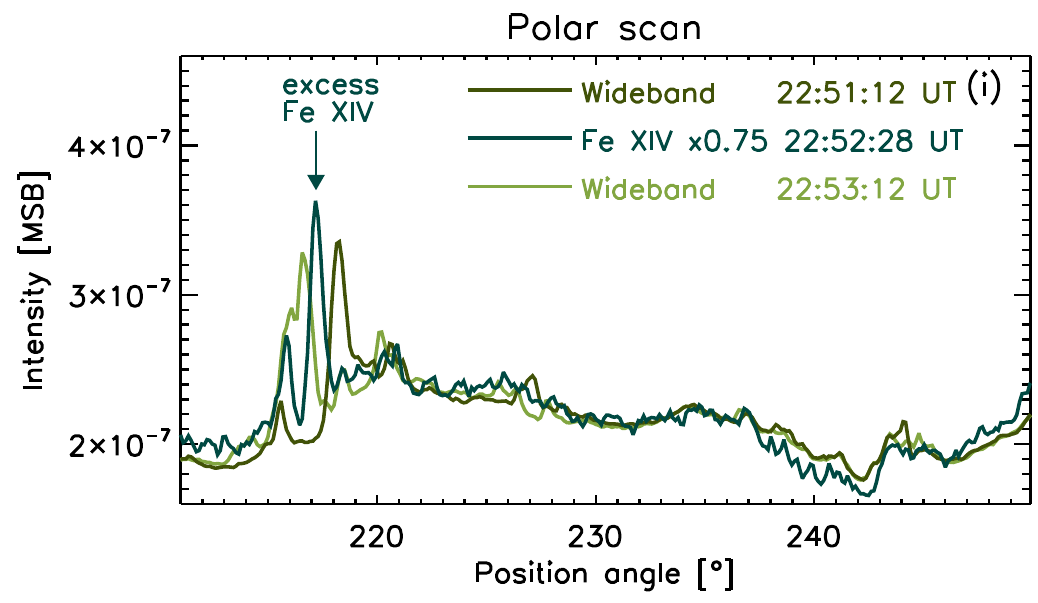}
  \caption{Summary of ASPIICS (a)--(c) and EUV 304\,\AA~observations (d)--(f) of the erupting prominence showing the FOV of various instruments and passbands. 
  Concentric circles in panel (b) denote the helioprojective distance from the solar disk center. Note that radial filter (RFILT) has been applied to panels (a)--(b). See text for details.
  Light green dashed lines in panel (b) denote radial cuts for intensity profiles shown in panels (g) and (h), while black dashed line denotes polar cut whose intensity profile is shown in panel (i).}
  \label{Fig:1}
\end{figure*}
%
%
%
\section{Observations of the Erupting Prominence of 2025 September 21}
\label{Sect:2}

On 2025 September 21, several erupting prominences occurred on the Sun (Figure \ref{Fig:1}). Here we study the prominence located above the SW limb. 

\subsection{Proba-3 Observations}
\label{Sect:2.1}

Proba-3 observed the studied prominence during its Orbit 355. Its ASPIICS instrument is an externally occulted coronagraph with low stray light and spatial resolution of 5.63$\arcsec$ \citep{Zhukov26}. The instrument carries several passbands, of which we use the \ion{He}{1} D$_3$, Wideband, and \ion{Fe}{14} 5303\,\AA~ones. The WB channel is 295.5\,\AA~wide and peaks at 5510.6\,\AA~\citep{Zhukov26}. Its signal is chiefly produced by Thomson scattering. The two other passbands are significantly narrower, and thus more sensitive to spectral line emission. The \ion{He}{1} D$_3$ passband peaks at 5876.1\,\AA~and is 21\,\AA~wide. The \ion{He}{1}\,D$_3$ line at 5877\,\AA~is formed in central cool prominence parts at temperatures of about 20~kK \citep{Gouttebroze09} or lower.  
The \ion{Fe}{14} 5303\,\AA~is a forbidden coronal line formed at about 2\,MK, and is observed in a passband that peaks at 5303.4\,\AA~and is about 5.4\,\AA~wide. Thus, the K-corona is present in both of these channels, along the line emission (and, depending on height, the F-corona). The cadence in \ion{He}{1} D$_3$ and \ion{Fe}{14} 5303\,\AA~passbands is 5 minutes, while the wideband (WB) images have a cadence of 1 minute, but with a gap when the \ion{He}{1} and \ion{Fe}{14} images were acquired. 

The erupting prominence is visible in all ASPIICS channels (Figure \ref{Fig:1}a--c), with highest contrast in the \ion{He}{1} D$_3$ one (Figure \ref{Fig:1}c). The radially filtered (see Appendix \ref{Sect:A}) Wideband data show bright $\Omega$-shaped erupting prominence constituting the core of the respective three-part CME stretching to well above 2 $R_\odot$ (Figure \ref{Fig:1}b). 

\subsection{EUV Observations}
\label{Sect:2.2}

Several EUV observations of this event are available, from Atmospheric Imaging Assembly onboard Solar Dynamics Observatory \citep[SDO/AIA][Figure \ref{Fig:1}d]{Lemen12}, Solar Ultraviolet Imager onboard GOES-R 18 satellite \citep[GOES-R/SUVI],[Figure \ref{Fig:1}e]{Darnel22} and Extreme-Ultraviolet Imager onboard STEREO-A spacecraft \citep[STEREO-A/EUVI,][Figure \ref{Fig:1}f]{Howard08}. Unlike SDO and GOES-R, STEREO-A is not located at the Sun-Earth line. 
On 2025 September 21, it was located 47$^\circ$ ahead of Earth 
with a light travel time to Earth $\sim397$~s. For comparison with AIA and SUVI, we rescaled EUVI observations to the angular size of the Sun as viewed from Earth (Figure \ref{Fig:1}f). The SDO/AIA has the highest spatial resolution (1.5$\arcsec$) and good cadence (12\,s) compared to other instruments. SUVI has resolution of about 5$\arcsec$, while for EUVI it is 3.8$\arcsec$. The cadence of their observations varies depending on the passband, and is typically on the order of minutes. The disadvantage of AIA is that its field of view (FOV) is relatively smaller, reaching only to 1.3--1.5 $R_\odot$ (Figure \ref{Fig:1}d--f).

The EUV imagers each contain multiple passbands observing plasmas at varying temperatures. The AIA (and also SUVI) have wide temperature coverage \citep[][]{ODwyer10,DelZanna13,Darnel22} that enable derivation of the differential emission measure \citep[DEM, e.g.,][]{Phillips08,Cheung15}. While we used the AIA EUV channels for derivation of DEM (Appendix \ref{Sect:B}), for examination of the evolution of the prominence we primarily used the 304\,\AA~and 211\,\AA~channels (Section \ref{Sect:3}). The 304\,\AA~channel is dominated by the \ion{He}{2} 303.8\,\AA~line, which is formed in the prominence-to-corona transition region (PCTR) at temperatures of about 80\,kK \citep{Gouttebroze09}. This channel contains relatively small contamination by coronal \ion{Si}{11} emission \citep{ODwyer10,Antolin24}. The sensitivity of the AIA 304\,\AA~channel has significantly degraded in orbit \citep[see][]{DosSantos21}. Consequently, there is little signal in the prominence -- only its lower legs are detected (Figure \ref{Fig:1}d). Contrary to that, the prominence is clearly visible in 304\,\AA~channels of both GOES-R/SUVI and STEREO-A/EUVI (Figure \ref{Fig:1}e--f). 

The AIA 211\,\AA~passband contains the strong \ion{Fe}{14} 211.3\,\AA~line \citep[along with multiple other cooler contributions, including transition-region lines, see][]{DelZanna11,DelZanna13}. This passband, along with the DEM reconstruction, is useful for studying the \ion{Fe}{14} emission which constitutes an EUV counterpart to the ASPIICS \ion{Fe}{14} channel (Section \ref{Sect:Fe14}). In addition to that, we also investigated the EUVI 195\,\AA~passband, dominated by \ion{Fe}{12} lines, formed in temperatures close to \ion{Fe}{14}, to study the long-term evolution of the prominence as it is heated to coronal temperatures (Section \ref{Sect:Inflows}). 



%
\subsection{H$\alpha$ observations}
\label{Sect:2.3}

The eruption was also observed by the The Solar Magnetic Activity Research Telescope \citep[SMART,][]{Ueno04}. 
Its 20-cm full-disk H$\alpha$ imager (telescope T1) is equipped with 0.25\,\AA~Lyot filter that scans the line with a 12\,second scan duration \citep{Ichimoto17}, cadence of 1\,min, and a pixel size of 0.58$\arcsec$. Here, we use the images obtained at center wavelength, as well as $\pm$0.5 and $\pm$1.25\,\AA. The SMART H$\alpha$ observations extend only to about 1.35\,$R_\odot$ at the location of the erupting prominence, and are affected by seeing and passage of cirrostratus clouds.

%
%
\begin{sidewaysfigure}
     \centering     
    \includegraphics[width=4.250cm,viewport= 0 28 245 248,clip]{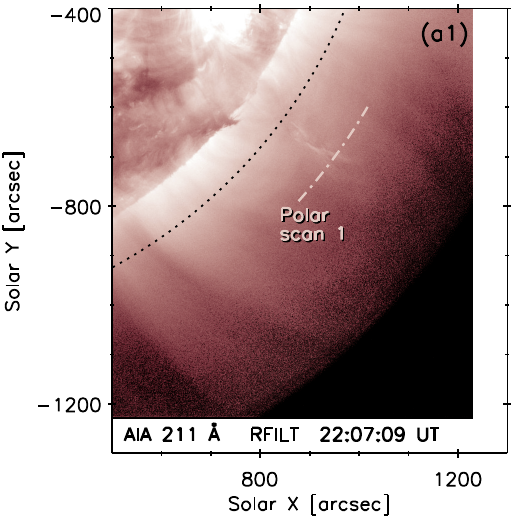}
    \includegraphics[width=3.378cm,viewport=50 28 245 248,clip]{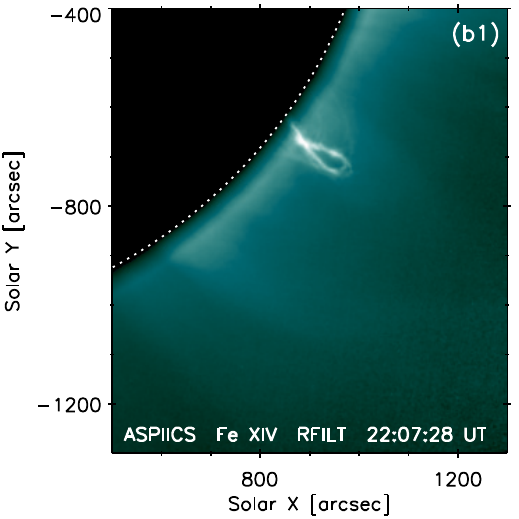}
    \includegraphics[width=3.378cm,viewport=50 28 245 248,clip]{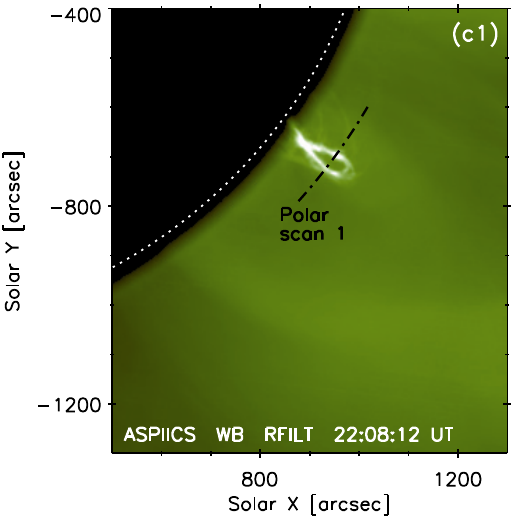}
    \includegraphics[width=3.378cm,viewport=50 28 245 248,clip]{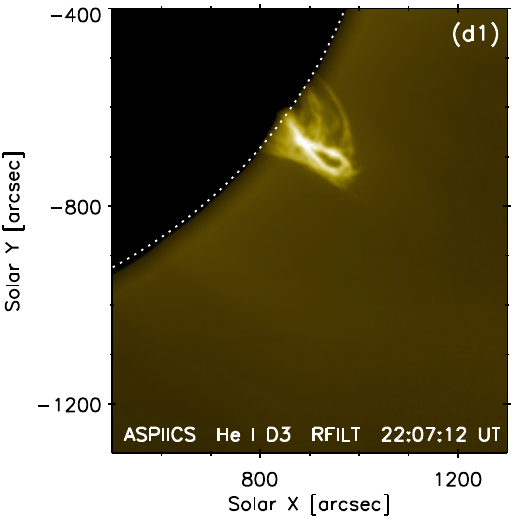}
    \includegraphics[width=3.378cm,viewport=50 28 245 248,clip]{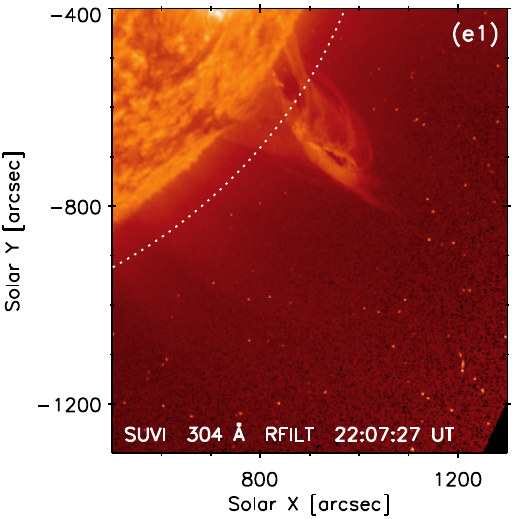}
    \includegraphics[width=4.250cm,viewport= 0 28 245 248,clip]{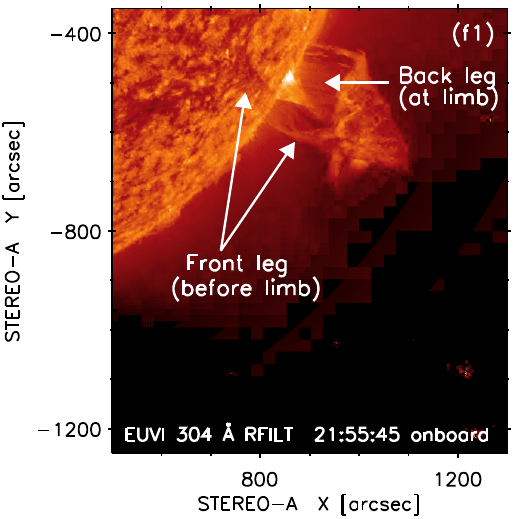}
    \includegraphics[width=4.250cm,viewport= 0 28 245 248,clip]{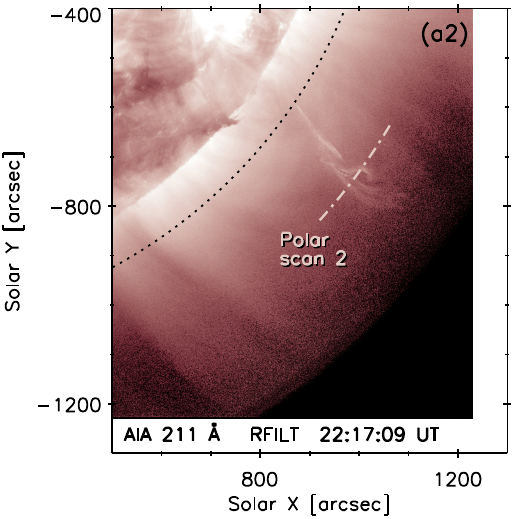}
    \includegraphics[width=3.378cm,viewport=50 28 245 248,clip]{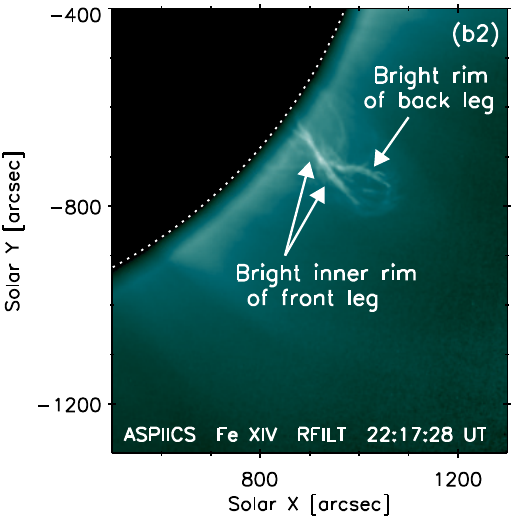}
    \includegraphics[width=3.378cm,viewport=50 28 245 248,clip]{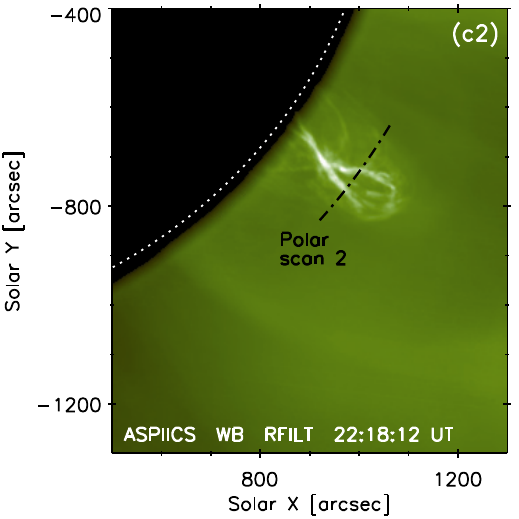}
    \includegraphics[width=3.378cm,viewport=50 28 245 248,clip]{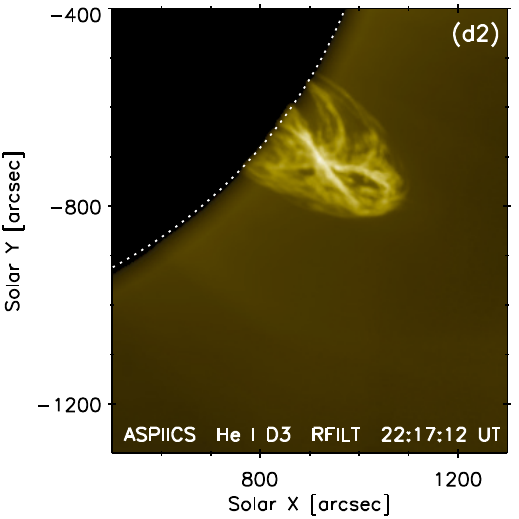}
    \includegraphics[width=3.378cm,viewport=50 28 245 248,clip]{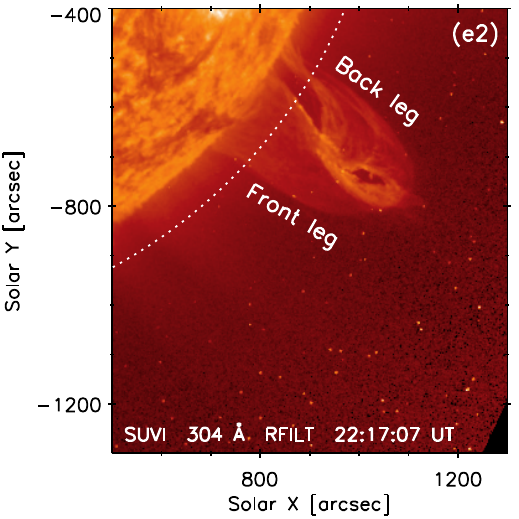}
    \includegraphics[width=4.250cm,viewport= 0 28 245 248,clip]{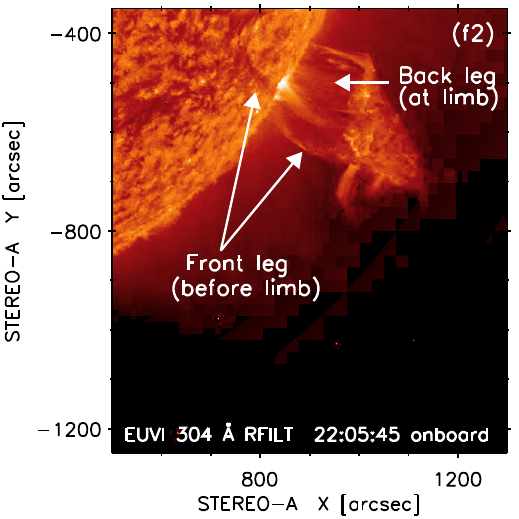}
    \includegraphics[width=4.250cm,viewport= 0 28 245 248,clip]{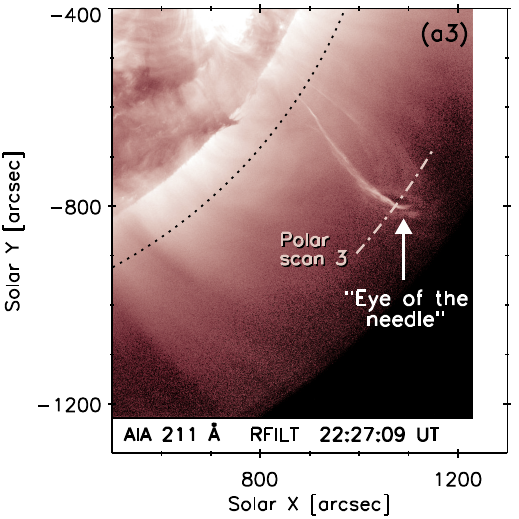}
    \includegraphics[width=3.378cm,viewport=50 28 245 248,clip]{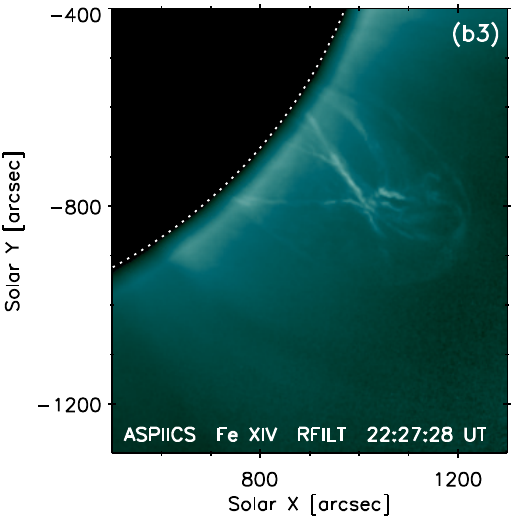}
    \includegraphics[width=3.378cm,viewport=50 28 245 248,clip]{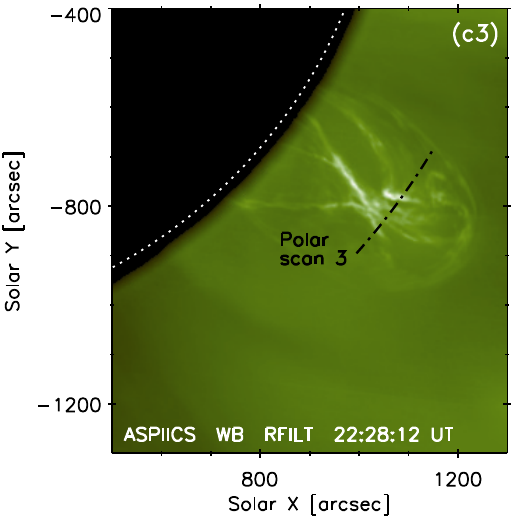}
    \includegraphics[width=3.378cm,viewport=50 28 245 248,clip]{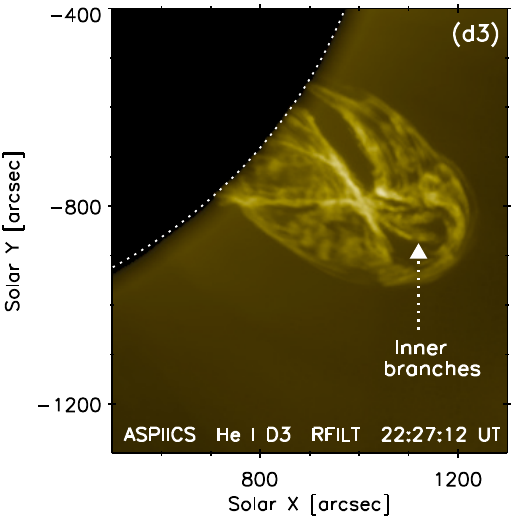}
    \includegraphics[width=3.378cm,viewport=50 28 245 248,clip]{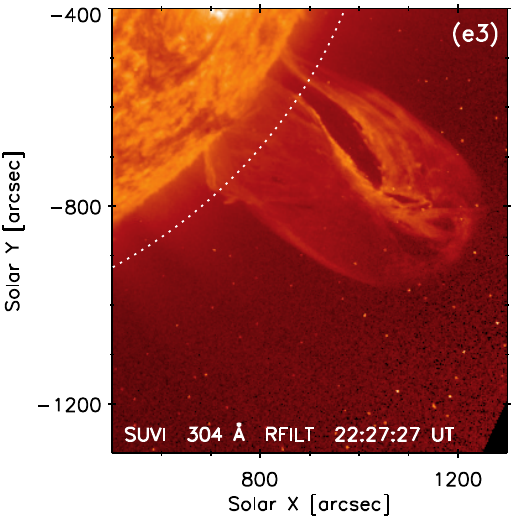}
    \includegraphics[width=4.250cm,viewport= 0 28 245 248,clip]{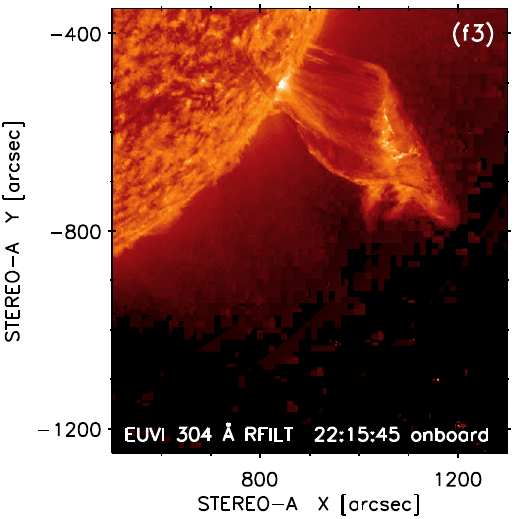}
    \includegraphics[width=3.669cm,viewport= 3  0  250 248,clip]{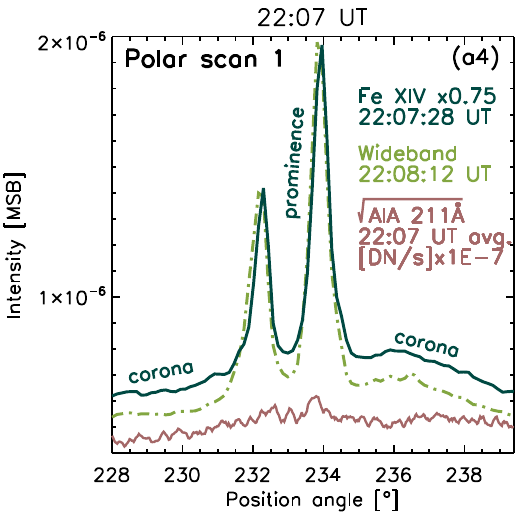} 
    \includegraphics[width=3.669cm,viewport=13  0 250 248,clip]{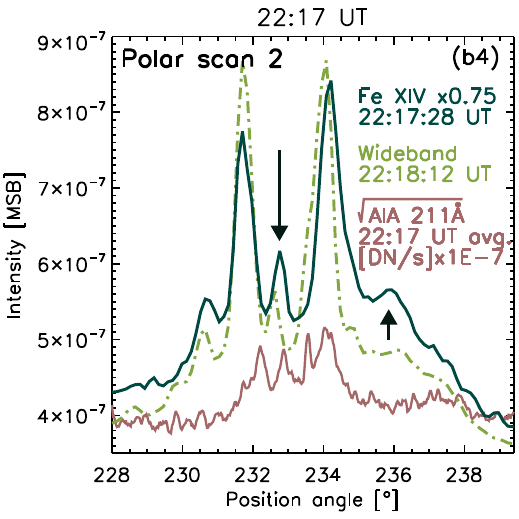}
    \includegraphics[width=3.669cm,viewport=13  0 250 248,clip]{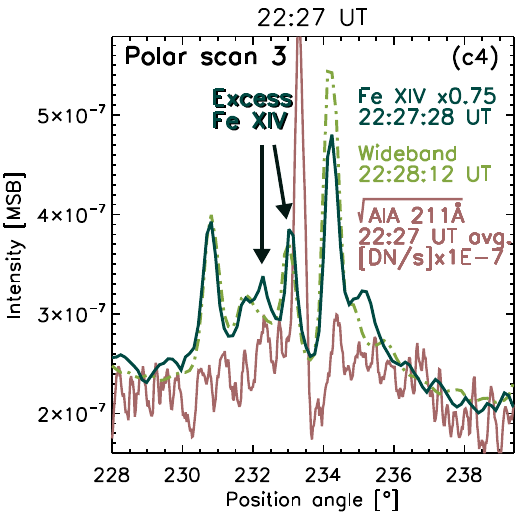}
    \includegraphics[width=3.378cm,viewport=50  0 245 248,clip]{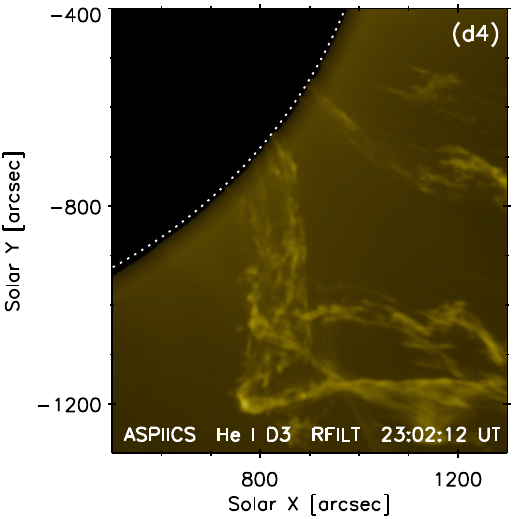}
    \includegraphics[width=3.378cm,viewport=50  0 245 248,clip]{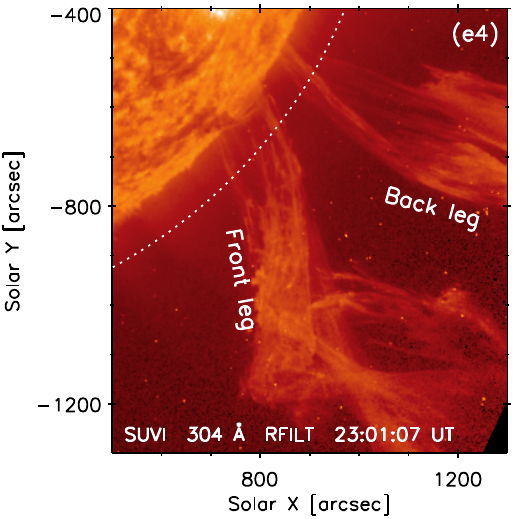}
    \includegraphics[width=4.250cm,viewport= 0  0 245 248,clip]{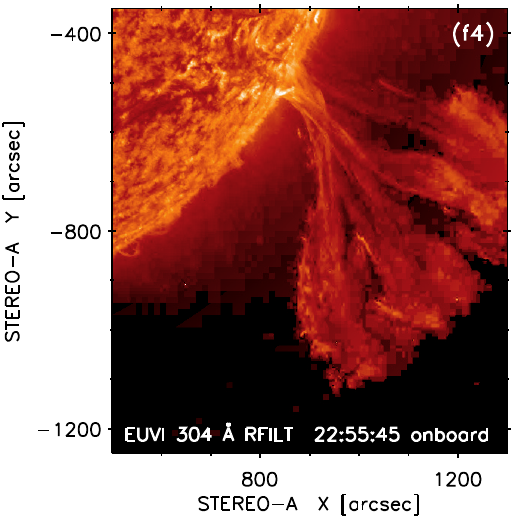}
  \caption{Evolution of the reconnecting erupting prominence observed in various wavebands. All images have been radially filtered above the solar limb. Panels (a4)--(c4) show polar profiles through polar scans 1--3 depicted in panels (c1)--(c3). See text for details. 
  An animation is available, spanning 21:40--23:00\,UT, with a real-time duration of 4\,s. The animation does not include intensity profiles through polar scans shown in panels (a4)--(c4).
  }
  \label{Fig:2}
\end{sidewaysfigure}
%
%
%
\begin{figure*}
     \centering     
    \includegraphics[width=4.207cm,viewport= 0 28 245 248,clip]{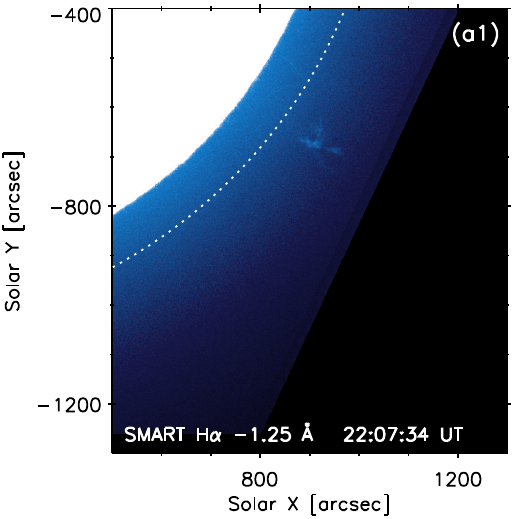}
    \includegraphics[width=3.348cm,viewport=50 28 245 248,clip]{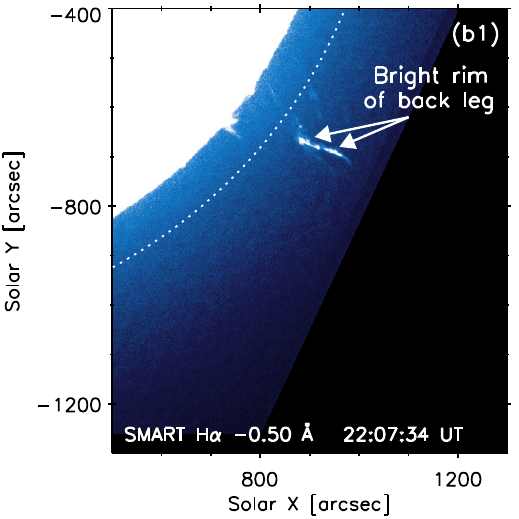}
    \includegraphics[width=3.348cm,viewport=50 28 245 248,clip]{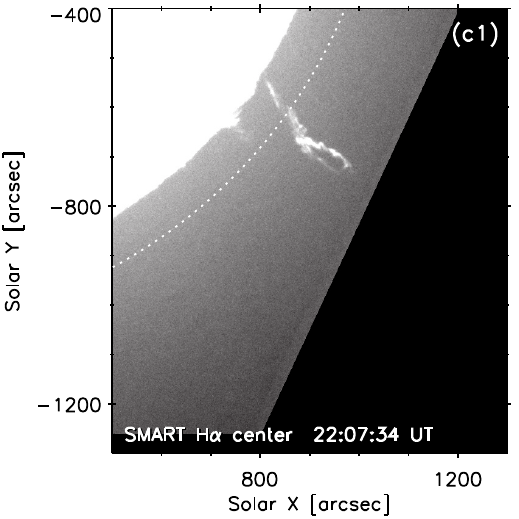}
    \includegraphics[width=3.348cm,viewport=50 28 245 248,clip]{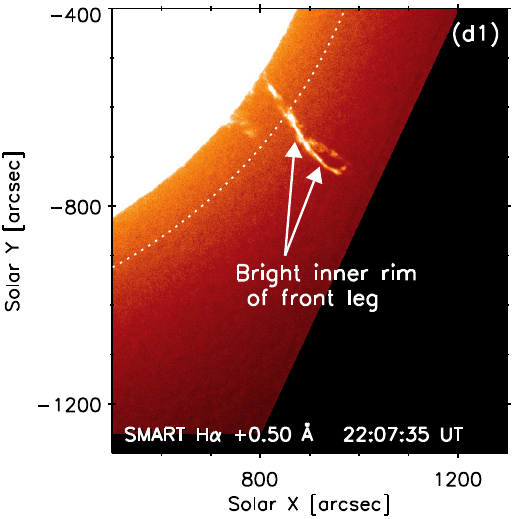}
    \includegraphics[width=3.348cm,viewport=50 28 245 248,clip]{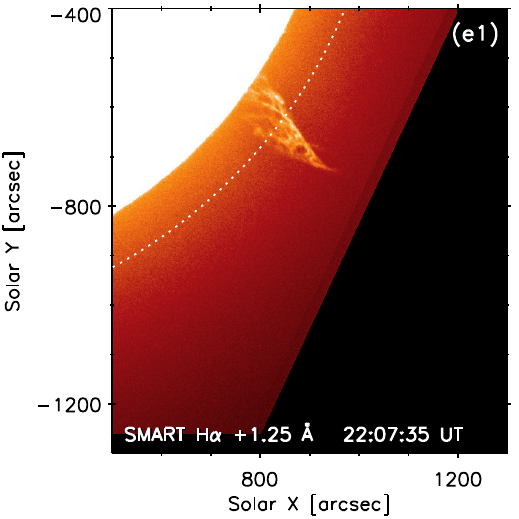}
    \includegraphics[width=4.207cm,viewport= 0  0 245 248,clip]{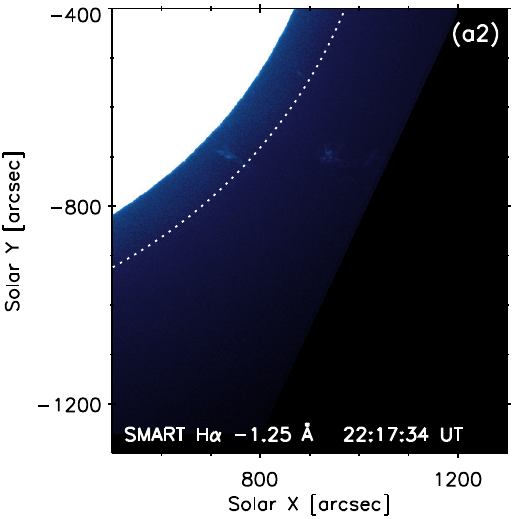}
    \includegraphics[width=3.348cm,viewport=50  0 245 248,clip]{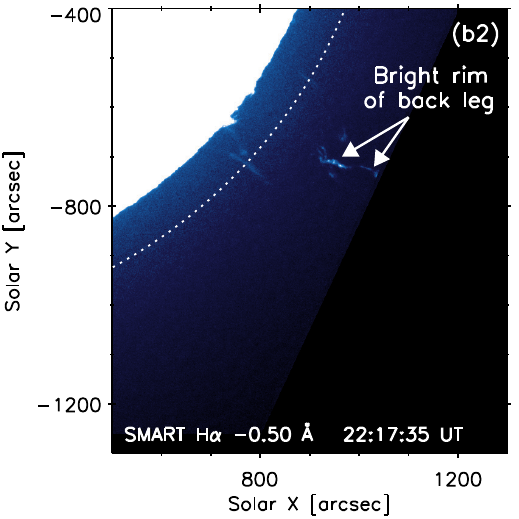}
    \includegraphics[width=3.348cm,viewport=50  0 245 248,clip]{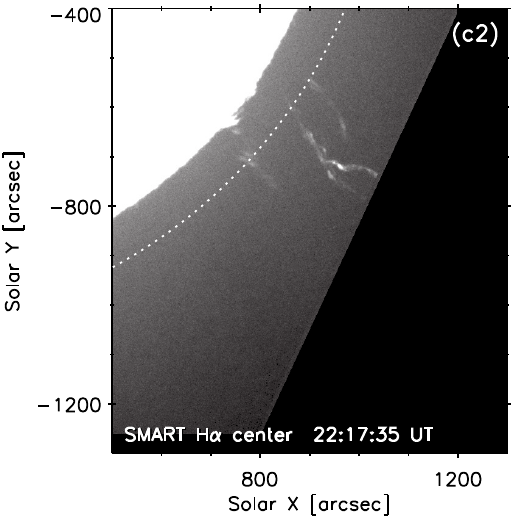}
    \includegraphics[width=3.348cm,viewport=50  0 245 248,clip]{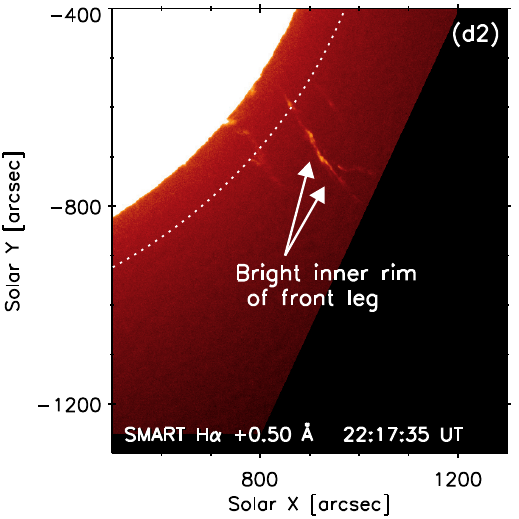}
    \includegraphics[width=3.348cm,viewport=50  0 245 248,clip]{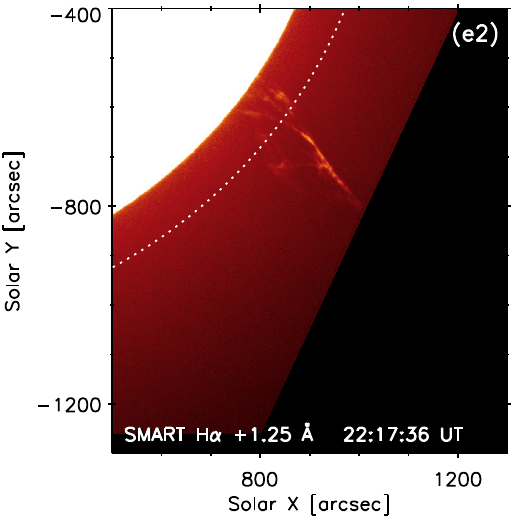}
  \caption{SMART T1 observations of the early stage of the erupting prominence at various positions in the H$\alpha$ line. The sky background is variable due to cloud passage.}
  \label{Fig:3}
\end{figure*}
%
%
%
\section{Observational Signatures of Leg--Leg (\textit{RR--RF}) Reconnection}
\label{Sect:3}


%
\subsection{Evolution observed by ASPIICS and in EUV}
\label{Sect:Evolution}

Initially, after 22:00\,UT, the prominence appears as a bright loop with crossed legs in the ASPIICS channels as well as 304\,\AA~(Figure \ref{Fig:2}(b1)--(e1)). In AIA 211\,\AA, which contains the strong \ion{Fe}{14} 211.3\,\AA~line, the prominence is relatively faint, but still distinguishable against the background corona (panel a1). From the vantage point of STEREO-A/EUVI, the prominence is located at the limb, with the southern and northern legs being in front of and behind the limb, respectively (Figure \ref{Fig:2}(f1)). Therefore, from the viewpoint of Proba-3 and Earth, the southern leg is still the front one, even if the legs appear crossed. Expansion of the erupting prominence means that both legs (composed of individual threads) increase in size. In all passbands, the inner rim of both legs is the brightest, with highest intensity recorded at or near the point of the leg crossing. 

After about 22:13\,UT, bright rising blobs and threads appear within the inner part of the crossing prominence loop. They are clearly seen at 22:17\,UT (see Figure \ref{Fig:2}(b2)--(e2) and the accompanying animation). At about 22:27\,UT, they form inner branches seen in all ASPIICS passbands (white arrow in Figure \ref{Fig:2}(d3)).  At this time, the expansion of the erupting prominence finally leads to the front and back legs separating from each other,  with the original crossing disappearing. Both legs however show substantial substructure, with several threads of different orientation within the front leg alone. These threads are best visible in the \ion{He}{1} D$_3$ channel of ASPIICS (panel d3). Contrary to that, the front leg appears much smoother in the 304\,\AA~channel of SUVI (panel e3). 
The reasons for this difference in appearance are the different formation temperatures (Section \ref{Sect:2}), as well as vastly different optical depths of the two He lines. First, while the \ion{He}{1} D$_3$ is typically formed in central cool parts of prominences and is likely optically thin \citep[e.g.,][]{Labrosse04,Labrosse16}, the Ly\,$\alpha$ \ion{He}{2} line at 303.8\,\AA~is formed in the PCTR and its optical depth in prominences is of the order of 10$^3$ or above \citep{Labrosse16,Zhang26}. Therefore, the appearance of smoothness in the 304\,\AA~passband is likely a consequence of the optical depth coupled with the fact that the PCTR is by its nature more extended than any chromospheric plasma visible in \ion{He}{1} D$_3$. Interestingly, many of the structures visible in \ion{He}{1} D$_3$ or 304\,\AA are not visible in hotter AIA~passbands, with the prominence in 211\,\AA~resembling only a thin bright ``needle'' (panel a3), whose ``eye'' corresponds to the inner branches seen in ASPIICS (compare panels a3 and d3).

Once the legs separate, the prominence continues erupting outward, accompanied by untwisting motions in both front and back legs (see panels c4--e4 and the animation accompanying Figure \ref{Fig:2}).

\subsection{Leg-Leg Convergence observed in H\,$\alpha$}
\label{Sect:Ha}

Although the SMART H$\alpha$ observations have a limited FOV and suffer from cloud passage, the erupting prominence is nevertheless clearly identified before about 22:17\,UT as the loop with crossed legs (Figure \ref{Fig:3}), whose brightest parts are the inner rims of both legs. Although there is some overlap between structures observed in individual channels, part of the back leg is blueshifted (panels a1--b1 and a2--b2), with the strongest blueshifts observed at the point of the crossing (panels a1 and a2), while the front leg is mostly redshifted (panels d1--e1 and d2--e2). This means that at least some parts of the oppositely-oriented legs are converging. We note that the inner rims of the converging legs are best visible at $\pm$0.5\,\AA~filtergrams, and that the convergence of prominence legs is a key observable for the leg--leg reconnection process \citep{Dudik19,Dudik22}. The implications for the reconnection dynamics are further discussed in Section \ref{Sect:Discussion_inflow}.

\subsection{Excess \ion{Fe}{14} signal within the erupting prominence}
\label{Sect:Fe14}

The presence of brightenings in an expanding, erupting prominence were recently attributed to heating of the prominence as a result of the prominence reconnecting in either \textit{RR--RF} or \textit{AR--RF} geometries \citep[see][]{Dudik22,Joshi25}. Since both ASPIICS and AIA observe \ion{Fe}{14} lines, we searched for signatures of the \ion{Fe}{14} emission that would signify the presence of heating in the prominence. The \ion{Fe}{14} passband of ASPIICS is contaminated by the white-light continuum originating due to Thomson scattering \citep[see][Figure 14 therein]{Zhukov26}. Although the continuum emission is also observed in the neighbouring Wideband channel, these contributions are not readily separable owing to a delay of 44\,s between the two channels and rapid evolution of the prominence. The relative in-flight calibration of the two passbands is also at present uncertain.

To circumvent these problems, we scaled the signal in the \ion{Fe}{14} passband, (normalized to units of mean solar brightness, MSB) to the signal in the Wideband in the far off-limb regions, where the least \ion{Fe}{14} emission is expected. We took two radial scans at position angles $\alpha$\,=\,175$^\circ$ through the southern polar region as well as $\alpha$\,=\,247$^\circ$ through the dark interior of the three-part CME, avoiding the filament (see Figure \ref{Fig:1}(b)). The resulting profiles are shown in Figure \ref{Fig:1}(g)--(h), showing that scaling the \ion{Fe}{14} channel by 0.75 matches its signal to Wideband far off-limb. This represents the maximum possible correction of the signal in the \ion{Fe}{14} passband, since the signal cannot drop below the contribution of the continuum. This is also possibly a strong overcorrection: First, the flatness of the $r^5$ radially filtered \ion{Fe}{14} images (Appendix \ref{Sect:A} and Figure \ref{Fig:1}a) already indicates that the \ion{Fe}{14} channel is dominated by an emission line. Second, the assumption of no \ion{Fe}{14} contribution at larger coronal heights may not be always correct. 
For example, the radial scan through the south polar region still contains excess \ion{Fe}{14} signal up to about 1.3\,$R_\odot$ (Figure \ref{Fig:1}g) even with the correction. Other examples can be seen in Figure 4 of \citet{Habbal13}, Figure 3 of \citealt{Habbal21}, and Figure 3 of \citet{Boe26}. 

To investigate the possible presence of \ion{Fe}{14} excess in the prominence, we took multiple polar scans (cuts) through the prominence at different positions and times. At 22:07, no excess of \ion{Fe}{14} was found anywhere in the prominence. This is illustrated in Figure \ref{Fig:2}(a4), where the polar scan 1 (located at altitude of 1.26\,$R_\odot$) goes through the upper prominence loop: The only \ion{Fe}{14} excess is found in the surrounding corona on both sides of the prominence, but not in the prominence itself. Corroborating that, the AIA 211\,\AA~passband only shows a very faint increase of 211\,\AA~signal in the location of the prominence. To suppress noise, the AIA 211\,\AA~polar scan was produced from an average of 5 images (22:07:09--22:07:57 UT) degraded to ASPIICS resolution. To facilitate easy comparison with ASPIICS (which has units of MSB), we plotted square root of the AIA 211\,\AA~signal multiplied by a factor $10^{-7}$.

Later, at 22:17\,UT, excess of \ion{Fe}{14} is present in the newly-appeared inner prominence branch. This is shown using the polar scan 2 located at 1.3\,\Rsun (panel c2), where the excess is denoted by a black arrow in panel (b4). At this time, the prominence is clearly discernible in AIA 211\,\AA~(panel a2), and the \ion{Fe}{14} excess corresponds to one of the AIA 211\,\AA~peaks (panel b4). Another possible \ion{Fe}{14} excess is detected in the rightmost part of the prominence (small black arrow in panel b4), although in this case, the enhancement of AIA 211\,\AA~is weak (see also Figure \ref{Fig:B}(c2) in Appendix \ref{Sect:B}).

At 22:27\,UT, the inner prominence branches are well developed, with a clear \ion{Fe}{14} excess detected by both ASPIICS (black arrows in panel c4) and AIA 211\,\AA~using the polar scan 3 through "the eye of the needle" (see Section \ref{Sect:Evolution}), although we note that the \ion{Fe}{14} excess detected by ASPIICS is not exactly co-spatial with AIA 211\,\AA. The contribution of the \ion{Fe}{14} to the AIA 211\,\AA~passband at the location of polar scan 3 is about 39\% (see Appendix \ref{Sect:B}).

The excess signal is also present, for example, at 22:52\,UT within the laterally expanding front leg (Figure \ref{Fig:1}i). Finally, as the quantitative estimates of the \ion{Fe}{14} excess above continuum depend on calibration, they are left for future work.

Finally, we did not find any signature of the plasma at flare temperatures in the hot channels of AIA, 94\,\AA~or 131\,\AA. This is probably due to the prominence being located at relatively large heights in the corona, where any such signal in an erupting flux rope would be too dispersed.

\begin{figure*}
    \centering     
    \includegraphics[width=4.40cm,viewport= 85 125 460 620,clip]{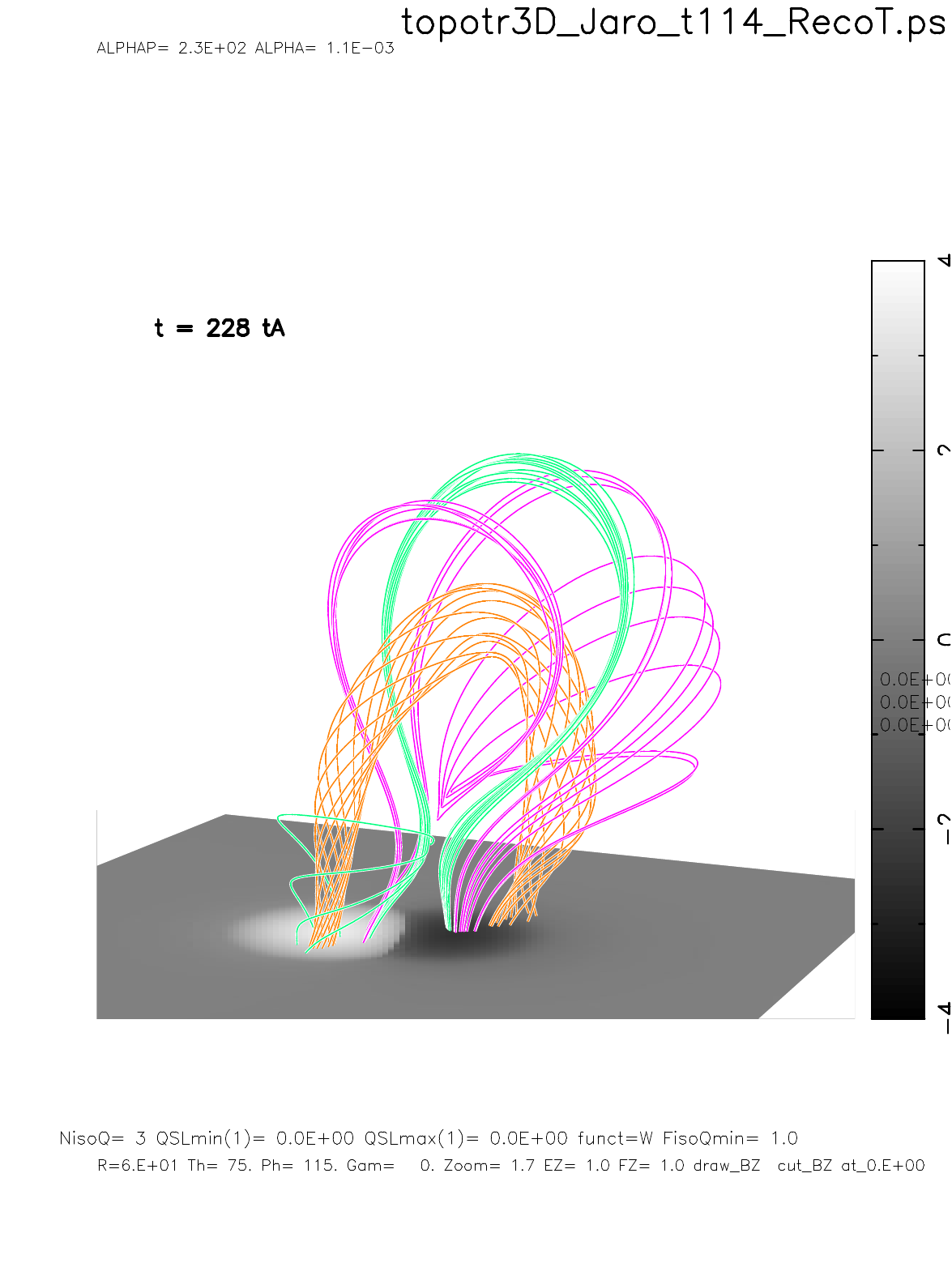}
    \includegraphics[width=4.40cm,viewport= 85 125 475 620,clip]{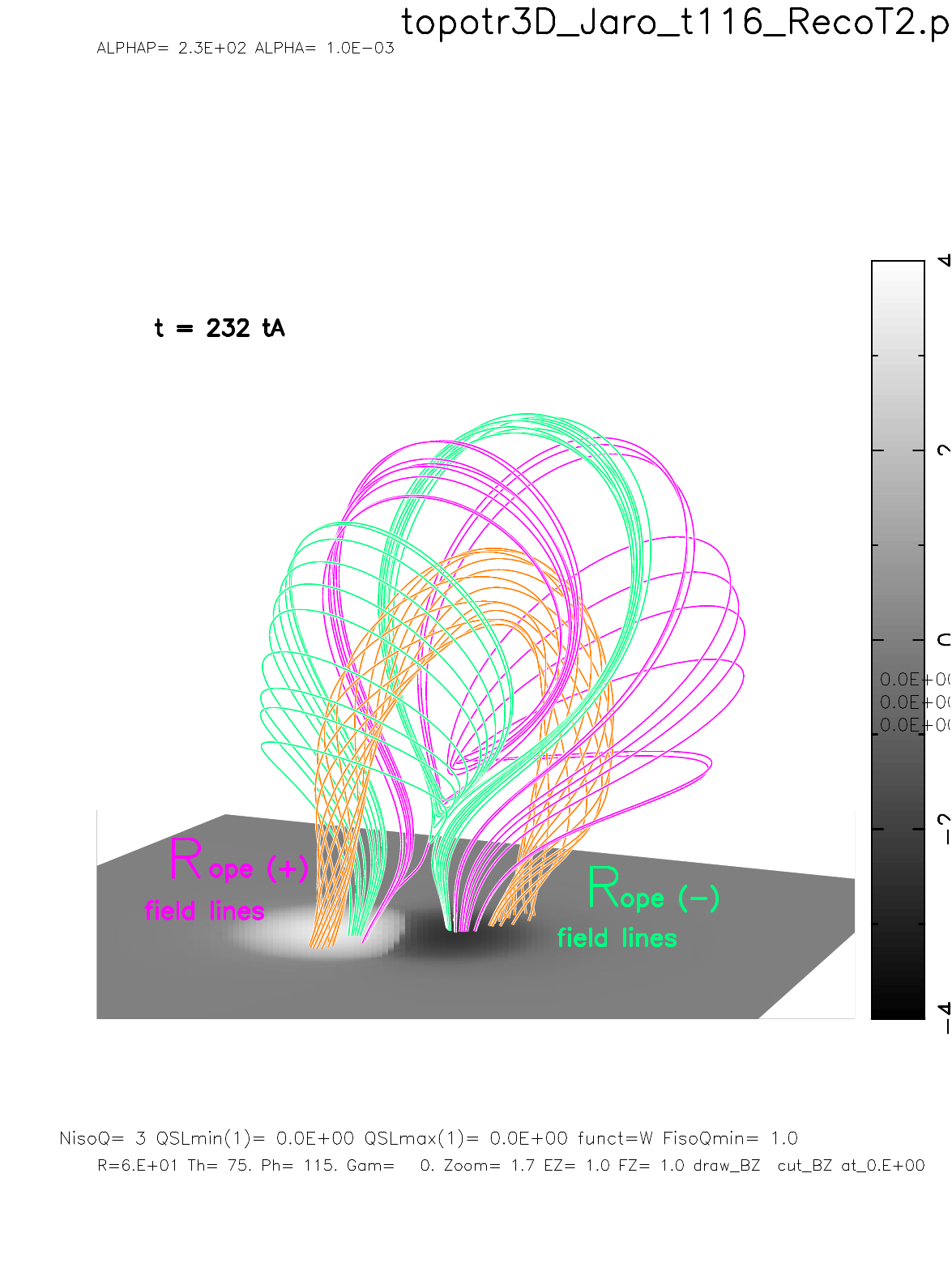}
    \includegraphics[width=4.40cm,viewport= 85 125 475 620,clip]{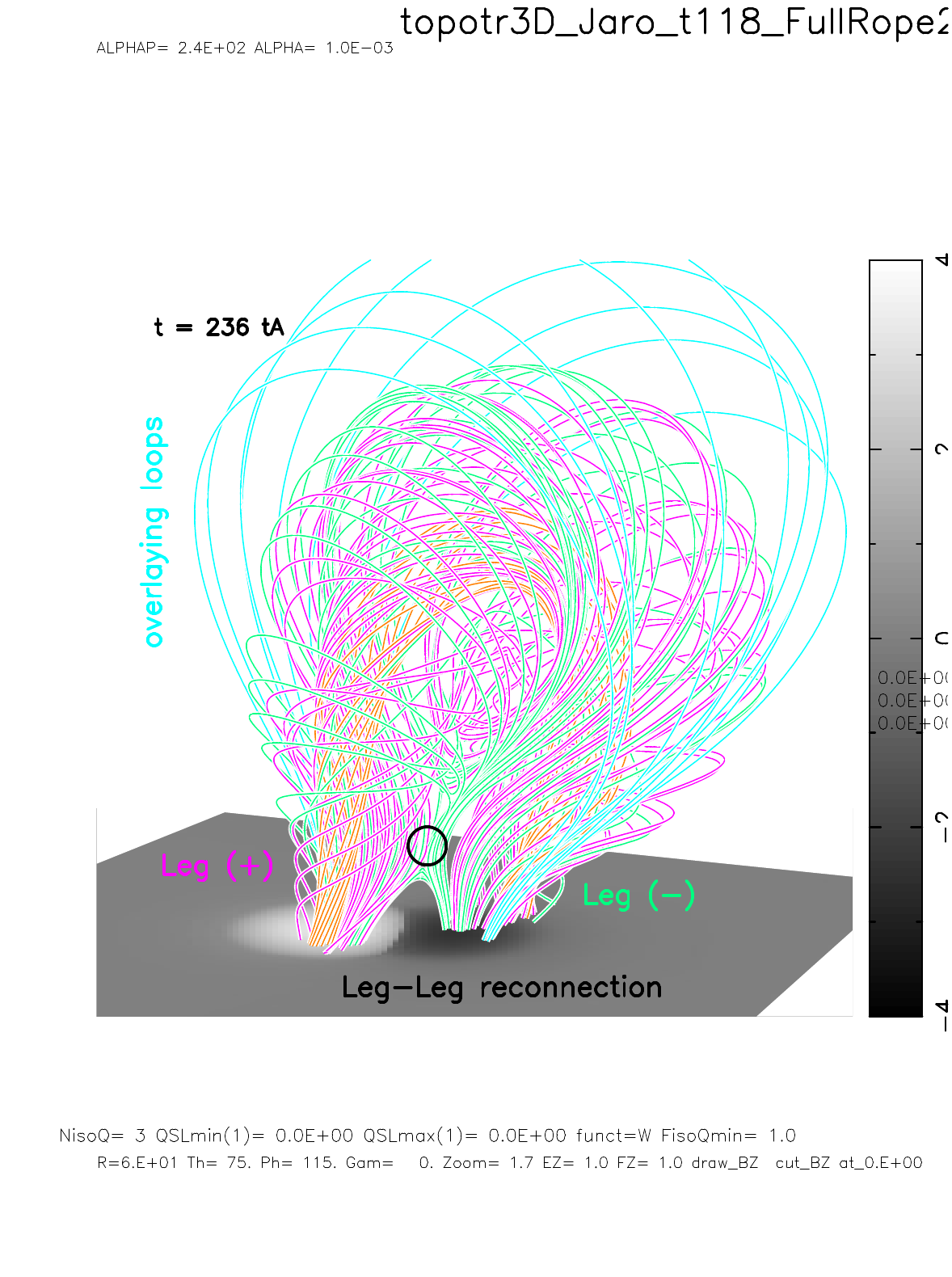}
    \includegraphics[width=4.40cm,viewport= 85 125 475 620,clip]{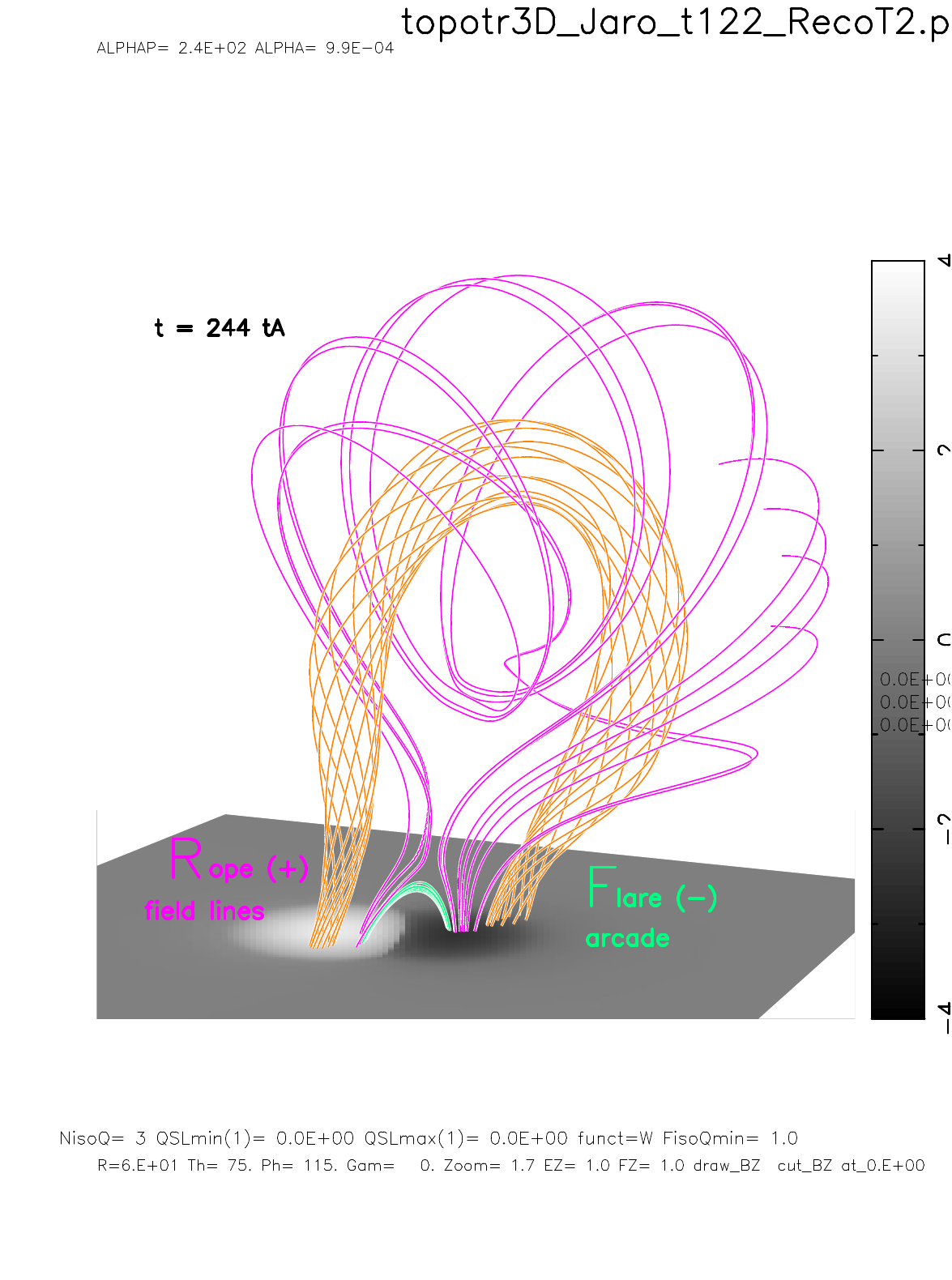}
    \includegraphics[width=4.40cm,viewport= 75 200 455 590,clip]{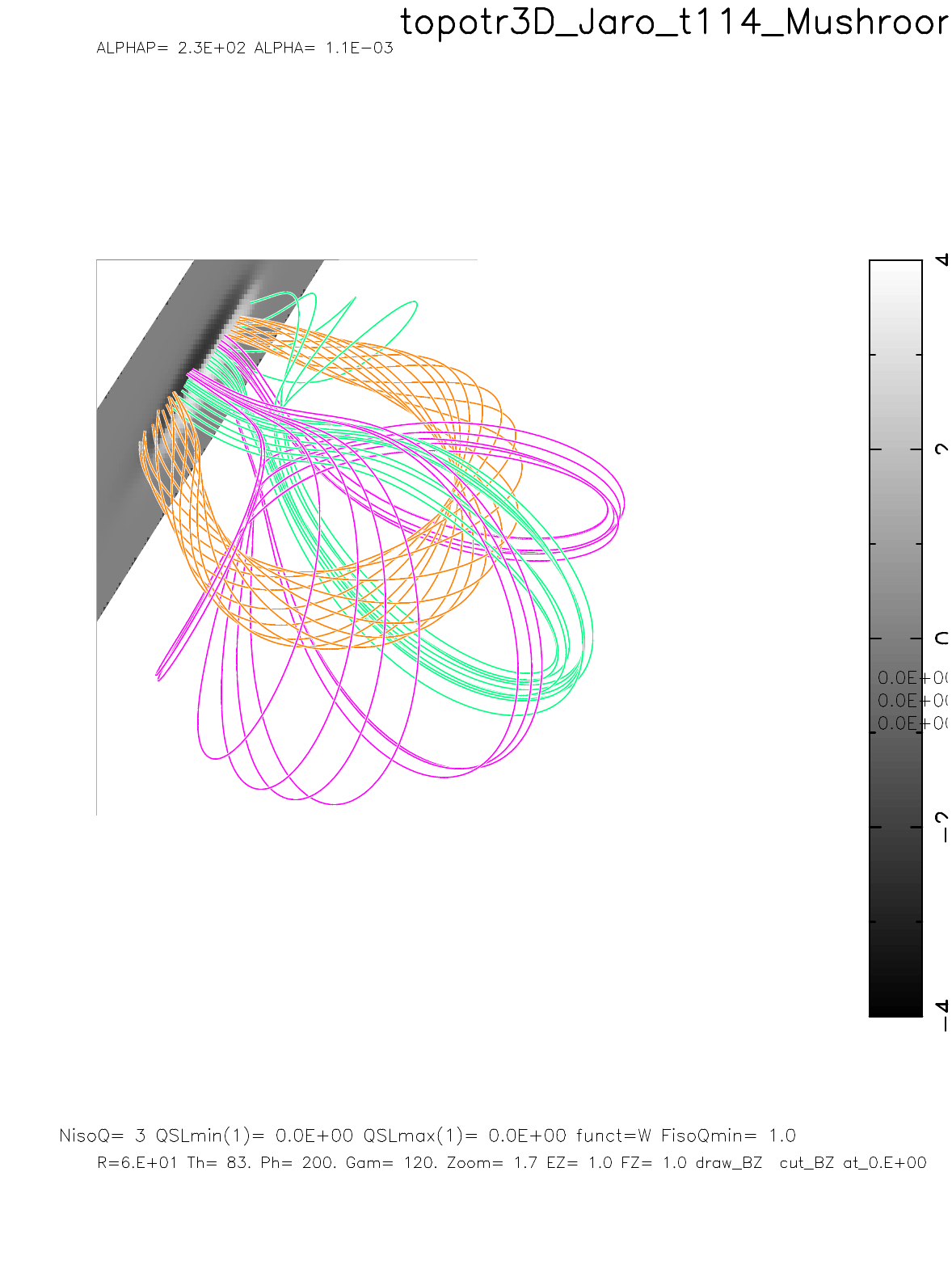}
    \includegraphics[width=4.40cm,viewport= 75 200 455 590,clip]{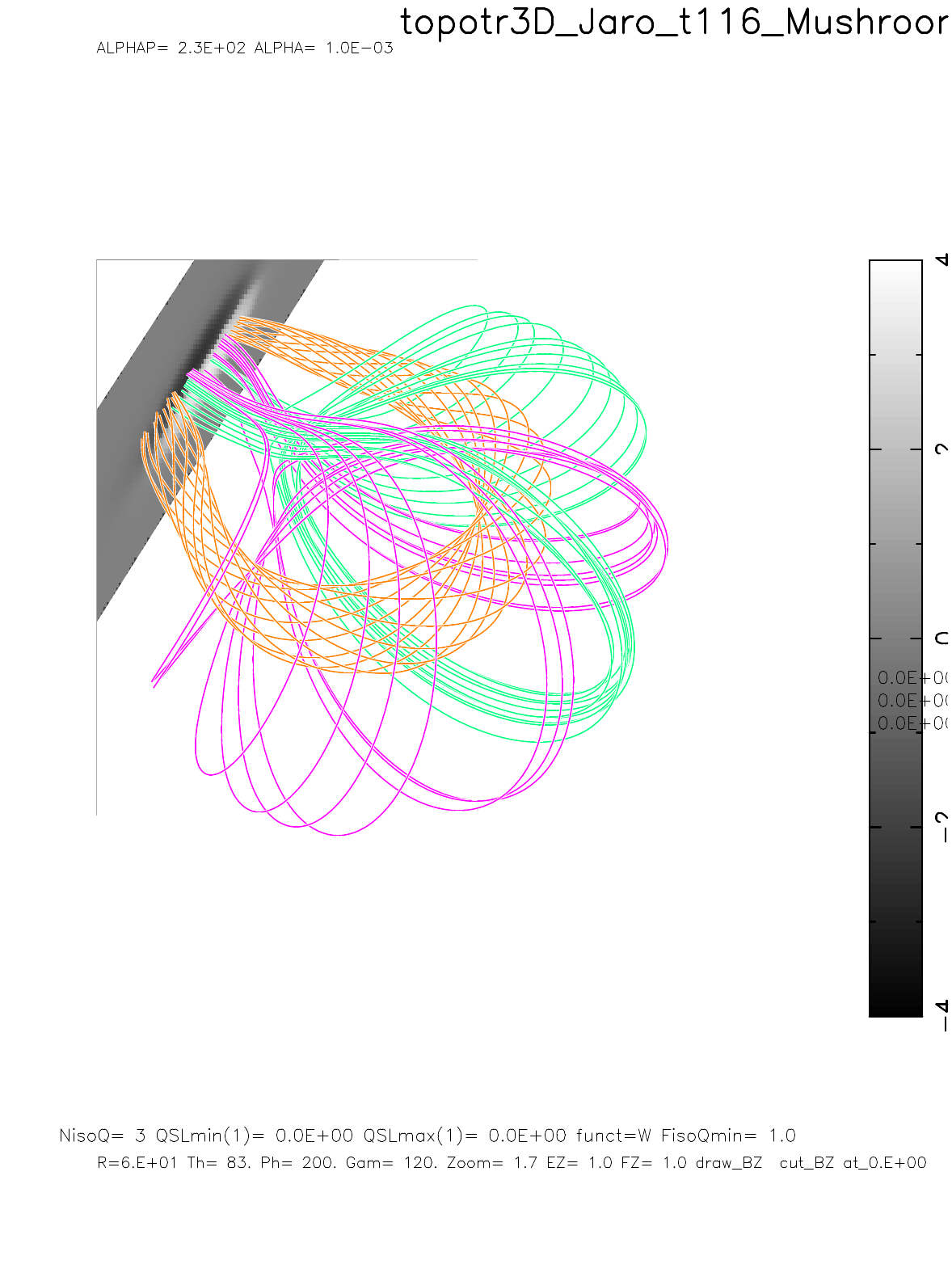}
    \includegraphics[width=4.40cm,viewport= 75 200 455 590,clip]{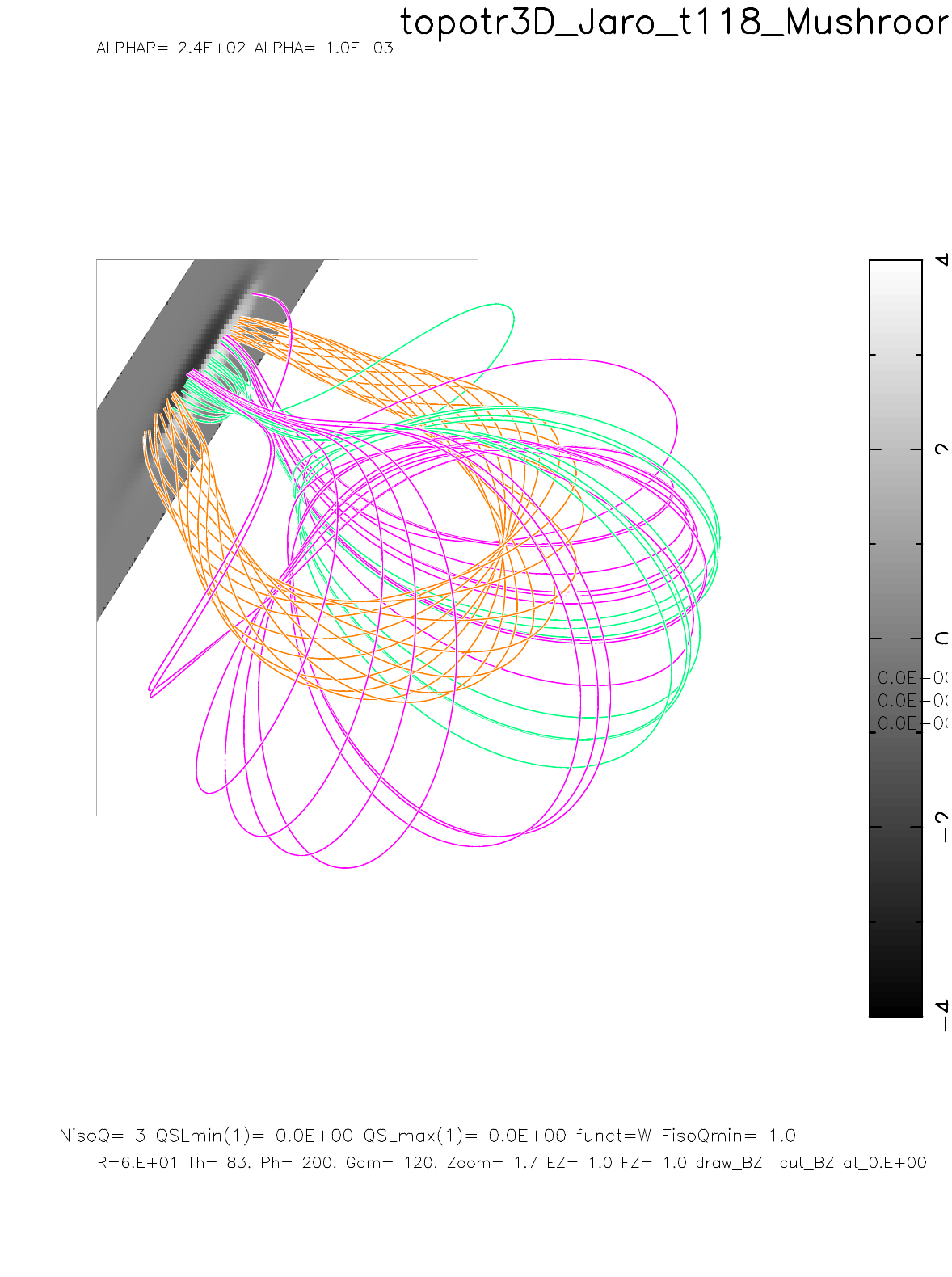}
    \includegraphics[width=4.40cm,viewport= 75 200 455 590,clip]{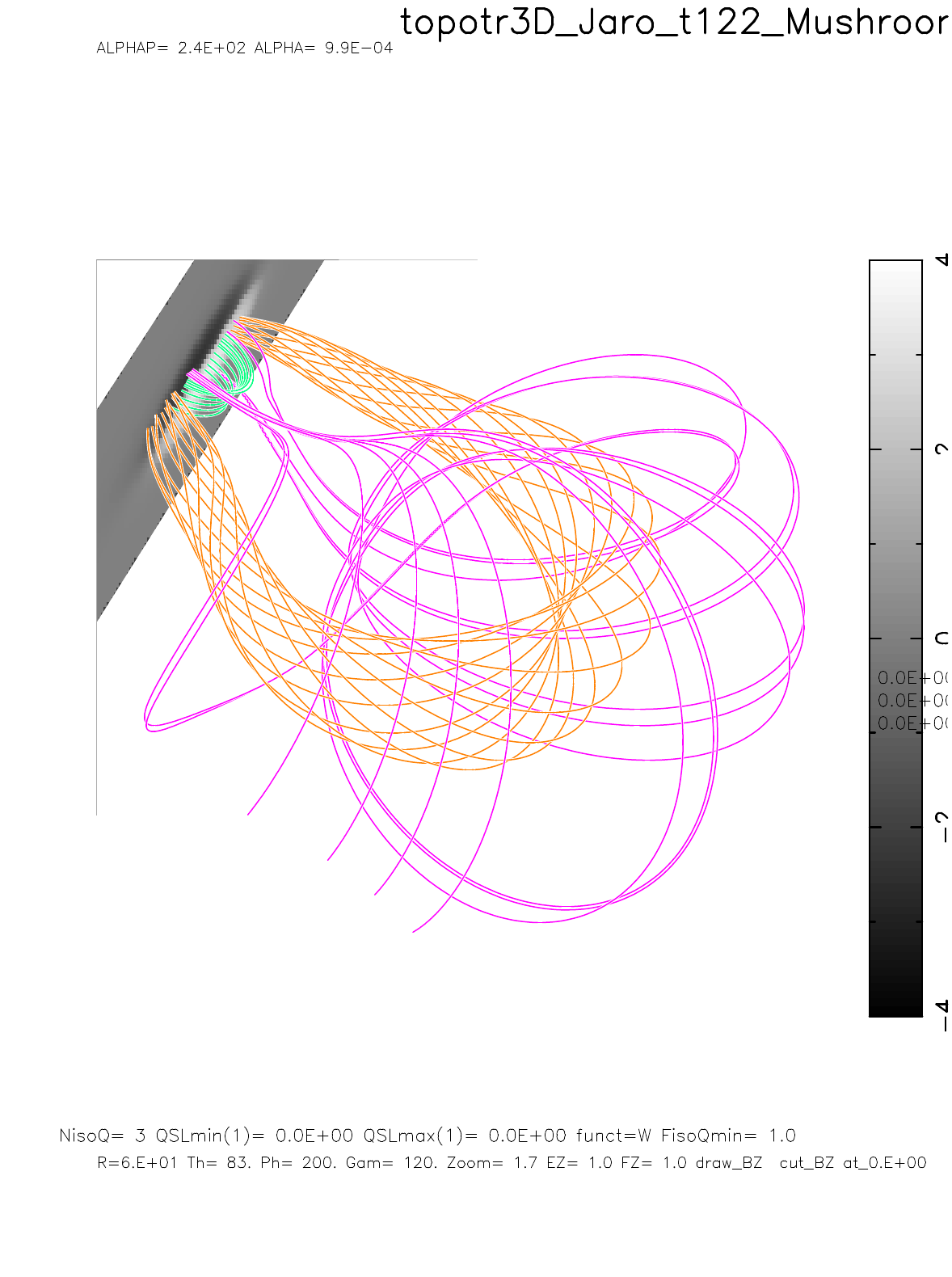}
  \caption{Leg-leg reconnection in the MHD model. \textit{Top row} shows the leg-leg reconnection, while the \textit{bottom row} shows the model oriented to be at the SW limb. Orange field lines denote the flux rope core, while green and pink field lines show a selection of reconnecting flux rope field lines. Time in the model units of $t_\mathrm{A}$ is indicated. The top panel at $t = 238 t_\mathrm{A}$ contains additional green and pink field lines of the flux rope, along with cyan overlying arcades, indicating the overall magnetic environment.
  }
  \label{Fig:4}
\end{figure*}
%
\section{Leg-leg Reconnection in the MHD Model}
\label{Sect:4}

To interpret these observations, we use the same MHD simulation from \citet[][run D2]{Zuccarello15} that was used by \citet{Aulanier19} to predict existence of the \textit{AR--RF} as well as \textit{RR--RF} (leg-leg) reconnections. In Figure \ref{Fig:4}, the torus-unstable 
erupting flux rope core (orange) is surrounded by weakly-twisted field lines of the flux rope envelope (green and pink). The latter actually originated from earlier reconnections \citep[see][as well as the evolution of the green footpoints between 228 and 232\,$t_\mathrm{A}$]{Aulanier19}. During $t$\,=\,232--244\,$t_\mathrm{A}$ (Figure \ref{Fig:4}) these envelope field lines further reconnect with one another into multi-turn flux rope field lines (pink in the right panel at 244\,$t_\mathrm{A}$) and into flare loops anchored in the middle of the erupting PIL (green at 244\,$t_\mathrm{A}$). These reconnecting pink and green field lines were there integrated from fixed footpoints in both polarities, following the procedure described in \citet[][Section 2.3 therein]{Aulanier19}. 
Additional non-reconnecting twisted-envelope field lines are plotted at 236\,$t_\mathrm{A}$, originating from selected footpoints surrounding the twisted core at the same distance as those of reconnecting field lines. Together with the other panels, this global plot of the entire flux-rope highlights that the \textit{RR-RF} reconnections occuring above the center of the flaring PIL do correspond to CME leg-leg reconnection. 

Orienting the simulation to approximate the viewpoint at the limb allows us to discern the nature of several observed features. First, before the leg--leg reconnection, at $t$\,=\,228\,$t_\mathrm{A}$, the reconnecting field lines converge to reconnect in the current sheet. This is in agreement with the observed blue and redshifts in H$\alpha$. Second, post-reconnection pink multi-turn field lines create new substructure around the original flux rope core. Even though the simulation is zero-$\beta$ and thus does not model the temperature, one can infer that the plasma trapped therein would likely be heated since these field lines originate from reconnection. This naturally explains the observed excess \ion{Fe}{14} signal within the inner branches (Figure \ref{Fig:2}).

We recall that this simulation is generic and thus not designed to fit this specific event. A noticeable difference is that no counterparts of the flux rope core (orange field lines) are identified in Figure \ref{Fig:2} from Earth viewpoint observations (but see Section \ref{Sect:Inflows}). Furthermore, the crossing legs have different orientation in the limb projection (bottom row of Figure \ref{Fig:4}). The possible reason is that the simulated eruption originates from a single bipole, while the observed eruption originates from a complex of active regions NOAA 14213 ($\beta \gamma / \beta \gamma$ configuration) and NOAA 14211 ($\alpha / \alpha$ configuration) with at least 3 different polarity inversion lines (PILs). Since the AR complex is far behind the limb as seen from Earth, it is nearly impossible to determine which PIL is the source, its orientation, or whether multiple PILs are involved.

\begin{figure*}
    \centering     
    \includegraphics[width=4.207cm,viewport= 0 30 245 225,clip]{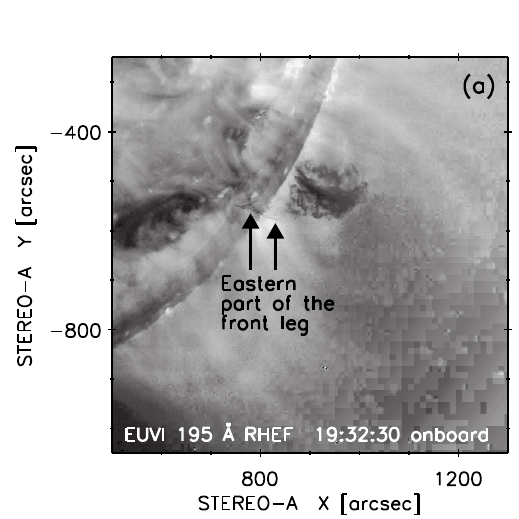}
    \includegraphics[width=3.348cm,viewport=50 30 245 225,clip]{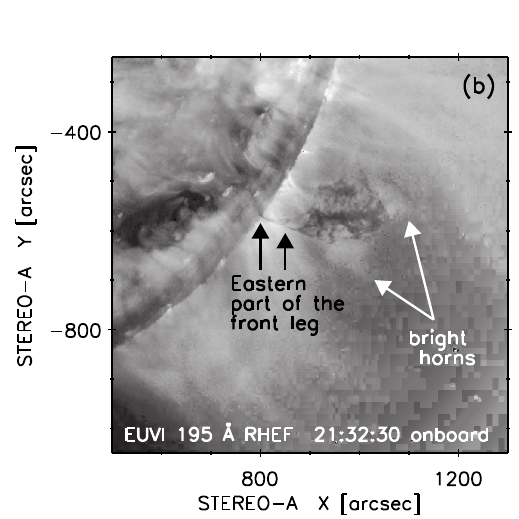}
    \includegraphics[width=3.348cm,viewport=50 30 245 225,clip]{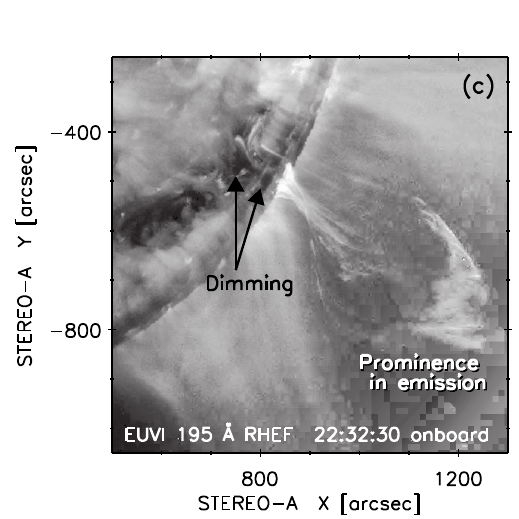}
    \includegraphics[width=3.348cm,viewport=50 30 245 225,clip]{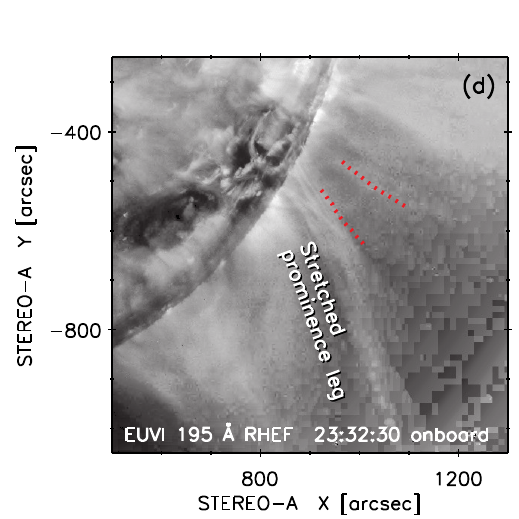}
    \includegraphics[width=3.348cm,viewport=50 30 245 225,clip]{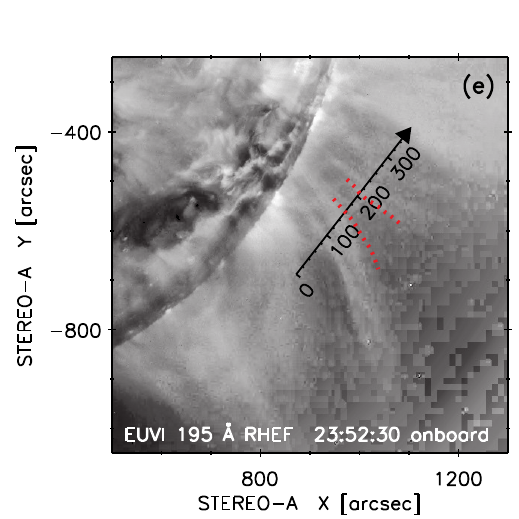}
    \includegraphics[width=4.207cm,viewport= 0  0 245 225,clip]{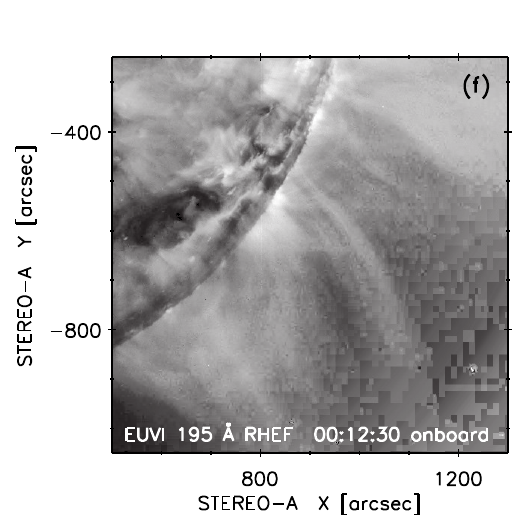}
    \includegraphics[width=3.348cm,viewport=50  0 245 225,clip]{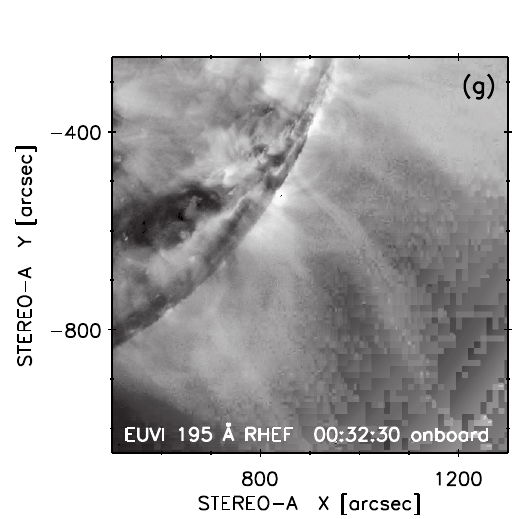}
    \includegraphics[width=3.348cm,viewport=50  0 245 225,clip]{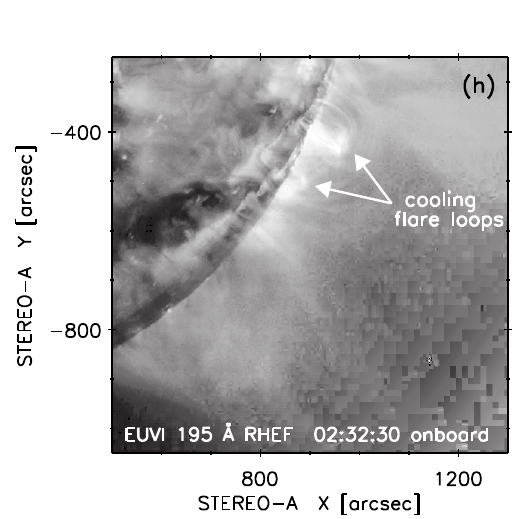}
    \includegraphics[width=6.696cm,viewport=50  0 475 240,clip]{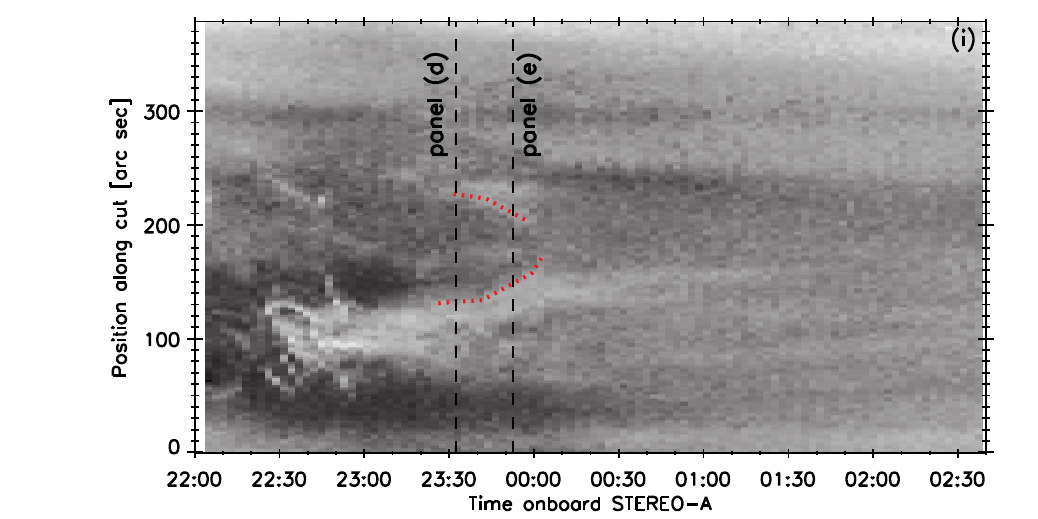}
  \caption{Long-term evolution of the eruption as observed by STEREO-A/EUVI 195\,\AA. A time-distance plot through a cut across the prominence legs (panel e) is shown in panel (i). An animation is available, spanning 18:00--03:00\,UT. Its real-time duration is 10\,s. The animation does not include the time-distance plot shown in panel (i).}
  \label{Fig:5}
\end{figure*}
%
%
\section{Long-Term Evolution and Inflows Observed During Late-Stage}
\label{Sect:Inflows}

Previously, \citet{Dudik22} reported leg-leg reconnection extending into the gradual phase of a filament eruption. To study the gradual phase in our event after the end of Proba-3 observations after 23:30\,UT, we used the STEREO-A/EUVI data, where the filament is located at the limb. The entire evolution is shown in Figure \ref{Fig:5}, where we applied the radial histogram equalization filter \citep[RHEF,][]{Gilly25} to visually compress the high dynamic range of intensities both at various heights and throughout the eruption. We chose the 195\,\AA~passband due to the highest cadence (about 2.5 min) and the fact that it is dominated by the \ion{Fe}{12} lines formed close in temperature to \ion{Fe}{14} (e.g., Figure 1.12 of \citealt{Phillips08} and \citealt{DelZanna13}). 

Before the eruption, the EUV prominence is an entirely dark absorption feature \citep[cf.,][]{Anzer05}. An eastern  part of the front leg (corresponding to the orange field lines in Figure \ref{Fig:4}) can be identified at 21:32\,UT and earlier. As the eruption commences, the prominence is immediately surrounded by bright diffuse plasma, creating the appearance of "horns" (Figure \ref{Fig:5}b). At about 22:05\,UT, the eastern part of the front leg progressively disappears, followed by appearance of coronal dimmings near the limb. At 22:32:30, the erupting prominence turned to be completely in emission, indicating that the plasma has been heated. This provides indirect support for our detection of \ion{Fe}{14} emission from the prominence (Section \ref{Sect:Fe14}), although we note that not every part of the prominence is visible in EUV (Section \ref{Sect:Evolution}). 

During the gradual stage, only the vertically stretched prominence legs remain visible (Figure \ref{Fig:5}d--g). These legs are diffuse, bright, and morphologically indistinguishable from open coronal loops. Their subsequent evolution is that of "coronal" inflow towards the presumed reconnection region, despite that in this case, this is a prominence undergoing leg-leg reconnection. Without examining the event's evolution, they may have been mistaken for true coronal inflows \citep[e.g.,][]{Yokoyama01,Zhu16} that occur due to reconnection of coronal arcades overlying the erupting flux rope.

To measure the inflow velocities of the leg-leg reconnection, we placed a cut approximately perpendicularly to these reconnecting filament legs, and through the point where they disappear. In the resulting time-distance plot (Figure \ref{Fig:5}i), a pair of reconnecting leg threads is denoted by the red dotted lines during about 23:30 -- 00:00\,UT. Their inflow velocities start at 2.0 and 4.4\,\kps, both later accelerating to about 16.5\,\kps, and for the southern leg, to about 48\,\kps. The respective converging threads are also traced out in Figure \ref{Fig:5}d--e. Unfortunately, EUVI does not contain a hot channel to observe the resulting 10\,MK flare loops \citep[cf.,][]{Dudik22}. Slow leg--leg reconnection and dispersal of the legs continues until they completely disappear at about 02:30\,UT, leaving only cooling flare loops seen several hours later (Figure \ref{Fig:5}h).

%
%
%
%
\section{Discussion}
\label{Sect:Discussion}

\subsection{Reconnection dynamics}
\label{Sect:Discussion_inflow}

Our observations allow us to estimate the inflow speed associated with the prominence leg-leg reconnection. The inner rims of both converging filament legs are best observed in H$\alpha$ $\pm$0.5\,\AA~passband, where they are the brightest at 22:07\,UT. A portion of the inner rim of the front leg is also observed in the H$\alpha$ +1.25\,\AA~passband, while only a small blob from the back leg is seen in the H$\alpha$ -1.25\,\AA~passband (Figure \ref{Fig:3}, panels a1--a2 \& e1--e2). These offsets from the H$\alpha$ line center correspond to Doppler shift from the line centroid of about 23\,\kps and 57\,\kps, respectively. Since the inner rims are fainter in the latter passband, and invisible in the H$\alpha$ $\pm$2.0\,\AA~one, we regard the latter velocity as an approximate upper limit on the inflow speed.
Furthermore, the leg-leg convergence resembling coronal inflows are also later observed by EUVI 195\,\AA. Their velocities are initially smaller, but later reach several tens of \kps. We note that these observed inflow velocities are in good agreement with typical velocities of reconnection inflows in the corona of 2.6--38\,\kps \citep[e.g.,][]{Narukage06,Zhu16}.

The inflow velocities in the MHD simulation is typically a few percent of the local Alfv\'{e}n speed $c_\mathrm{A}$ \citep[see Figure 7g-h of][]{Zuccarello17}. While the coronal Alfv\'{e}n speed in the simulation is unity, a rough estimate of the inflow speed can be however obtained considering that typical coronal Alfvén velocities are about a few hundred \kps (see, e.g., Figures 6-7 of \citeauthor{Warmuth05} \citeyear{Warmuth05}; Figure 7 of \citeauthor{Regnier08} \citeyear{Regnier08}, and Figure 14 of \citeauthor{Liu14} \citeyear{Liu14}). Considering for simplicity a value of $c_\mathrm{A}$\,=\,500\,\kps, and inflow velocity of about 0.05 $c_\mathrm{A}$ \citep[see also][]{Narukage06,Zhu16}, we obtain inflow velocities on the order of 25\,\kps, in good agreement with the observed ones.

Contrary to inflow, the reconnection outflow velocity is difficult to estimate. This is not possible from the H$\alpha$ line observations, since the post-reconnection plasma has been heated. Estimates from the \ion{Fe}{14} observations are hampered by the fact that the post-reconnection structures are not composed of easily trackable individual bright blobs, but are rather quasi-continuous (Figure \ref{Fig:2}, panels a2--a3 and b2--b3). While a rough estimate of 233\,\kps can be made from the fact that between 22:17\,UT and 22:27\,UT the \ion{Fe}{14} excess region (Section \ref{Sect:Fe14}) moves from about 1.3 to 1.4\,\Rsun, this value is likely dominated by the velocity of the erupting prominence. Furthermore, the post-reconnection structures are still a portion of the erupting flux rope itself, and are thus also influenced by the velocity of the eruption as well. 

\subsection{Prominence heating mechanisms}
\label{Sect:Discussion_heating}

Magnetic flux ropes or their part can be heated via multiple mechanisms, including reconnection of the erupting flux rope itself. While the RR--RF reconnection predicts heating of the inner (reconnecting) prominence threads, the STEREO-A/EUVI 195\,\AA~observations indicate that the entire prominence eventually turns to an emitting feature after 22:32\,UT. Therefore, we now proceed to discuss possible alternative prominence heating mechanisms.

First, the three-dimensional AR--RF (arcade-to-flux rope) reconnection geometry \citep{Aulanier19} has been documented to occur in other filament eruptions, including those also showing leg-leg reconnection \citep[see][]{Dudik19,Lorincik19,Dudik22}. The AR--RF is a generic process expected to occur in any flux rope eruption, and is related to the drift of the erupting flux rope footpoints. Its observational identifications typically relied on the observed evolution of the ribbon hooks \citep[see, e.g.,][and references therein]{Lorincik19,Dudik19,Dudik25,Joshi25}. This is not readily done in our case, since the filament eruption is located at the STEREO-A limb and thus about 47$^\circ$ behind the Earth's limb. Since the AR--RF reconnection and the associated footpoint drift lead to rebuilding of the flux rope via erosion of the original legs and buildup of new flux rope field lines from the outside \citep{Aulanier19}, the associated heating signatures within the flux rope are expected to be located primarily at the prominence outer flanks, and not in its innermost branches. The disappearance of the eastern part of the front leg as observed by EUVI 195\,\AA~followed by appearance of dimmings is likely a signature of this reconnection geometry. Therefore, even if we consider the presence of AR--RF reconnection geometry probable in the studied eruption, it is likely not the candidate to explain the observed \ion{Fe}{14} enhancements in the prominence inner branches.

Second, nanojets can occur in prominences if the flux rope field lines show small misalignments. 
They were observed to be less than about 2\,Mm long, and lasted less than 15\,s \citep{Antolin21,Gao25}. Although observed primarily in transition-region lines, they also produced signatures in coronal AIA passbands including AIA 211\,\AA, and can lead to plasma heating to at least 2\,MK. \citet{Gao25} reported nanojets in a leg of an untwisting erupting filament, where they 
were oriented nearly perpendicularly to the filament leg. 
While presence of nanojets cannot be ruled out in our erupting filament, since they may be a generic phenomenon, their typical sizes are comparable to a single ASPIICS pixel, or about twice the AIA resolution. Considering also their short lifetimes, it is unlikely we would be able to even detect them. While they could occur anywhere within our filament, since they require only small misalignments of individual threads within a single leg, 
we deem it unlikely they would be clustered specifically near the crossing point of the two converging legs, where the mismatch between the magnetic field orientation is largely oppositely-oriented; that is, its mismatch is much greater than previously reported with respect to nanojets. Rather, the present multi-wavelength observations, along with the extent of the filament inner branches observed in emission in \ion{Fe}{14} point to the leg-leg reconnection at about 22:17\,UT as the more straightforward explanation.

Third, heating of the entire prominence can occur if its twisted flux rope is kink-unstable. In that case, development of current sheets would be expected all along its length \citep[e.g.,][and references therein]{Torok04,Hood09,Kliem10}. While this is expected to lead to heating of the entire prominence, it is again unlikely to explain the occurrence of localized \ion{Fe}{14} excess in the inner branches (Section \ref{Sect:Fe14} and \ref{Sect:B}). Still, it is conceivable that this process is at work in our eruption at a later time, when enough post-reconnection multi-turn field lines originating from the RR--RF reconnection themselves become kink-unstable. However, presence of such additional kink instability in an already torus-unstable erupting flux rope has, to our knowledge, not been studied yet.

In summary, we cannot rule out presence of additional heating mechanisms operating within the evolving prominence. Still, none of these would explain the localized observed signatures of the leg-leg reconnection, in particular the associated excess \ion{Fe}{14} emission specifically in its inner branches above and after the converging filament legs.

%
\section{Summary}
\label{Sect:Summary}

We studied the occurrence of leg-leg reconnection in one of the erupting prominences observed by multiple instruments, including the ASPIICS coronagraph onboard Proba-3 during its Orbit 355. To interpret key observed features we used an MHD model of the eruption of a weakly twisted flux rope.

The ASPIICS coronagraph detected the prominence in all three channels up to several solar radii. 
The Wideband channel shows that the prominence constitutes the core of a three-part CME, while the \ion{He}{1} D$_3$ channel shows significantly more substructure in the prominence not captured in the EUV \ion{He}{2} 304\,\AA. Initially, the prominence resembled a loop with crossing legs, with the brightest part being the inner rims of both legs located near the point of crossing. STEREO-A observations allowed us to identify the front and back legs, respectively, while H$\alpha$ observations from the ground-based SMART telescope at various positions in the line showed that these legs are converging. Subsequently, inner branches appeared within the main prominence loop, showing excess \ion{Fe}{14} emission using both ASPIICS and AIA 211\,\AA. With the help of the MHD model, these inner branches were interpreted as multi-turn flux rope field lines originating from the leg-leg (\textit{RR--RF}) 3D reconnection geometry. Finally, EUV observations from STEREO-A showed that the entire prominence turns to emission during the course of the eruption, and that leg-leg reconnection in the late stage resembles coronal inflows.

These observations show that leg-leg reconnection occurs during the entire course of the eruption and leads to heating of the portion of the prominence material at least to coronal temperatures. As noted in previous studies \citep{Aulanier19,Jiang21,Dudik22}, this 3D reconnection geometry removes overall flux from the flux rope, while increasing twist of its part. Therefore, the leg-leg reconnection represents an important process influencing the early evolution of the CME in the low and middle corona. We found that clues to the occurrence of this process are scattered across different multiwavelength observations. Without Proba-3, it would not be possible to discern it from EUV observations alone, and at such relatively large heights in the corona.

\begin{acknowledgements}
We thank the referees for comments that helped to improve the manuscript. J.D., S.G., P.S., P.H., and S.J. acknowledge support from the Czech Science Foundation, grant No. GACR 25-18282S, and institutional support RVO:67985815 from the Czech Academy of Sciences. S.S. acknowledges the Belgian FED-tWIN program. J.D. and S.S. were also partially supported by the International Space Science Institute (ISSI) in Bern, through ISSI International Team project \#23-572. G. A. was supported by by the Appel \`a Proposition de Recherche of CNES/SHM and by the Action Th\'{e}matique Soleil-Terre (ATST) of CNRS/INSU PN Astro, also funded by CNES, CEA, and ONERA. P.H. acknowledges support by the
program ’Excellence Initiative - Research University’ for years 2020-2026 at University of Wroclaw, project no. BPIDUB.4610.96.2021.KG. S. J. acknowledges support from the Slovenian Research Agency No. P1-0188. P.L. acknowledges financial support from the Centre national d'études spatiales (CNES) in the framework of the Proba-3 mission.
The ASPIICS data are courtesy of the Proba-3/ASPIICS consortium. The ASPIICS project is developed under the ESA’s General Support Technology Programme (GSTP) and the ESA’s PRODEX Programme thanks to the contributions of Belgium, Poland, Romania, Italy, Ireland, Greece and the Czech Republic. The ROB team thanks the Belgian Federal Science Policy Office (BELSPO) for financial support in the framework of the ESA PRODEX Programme with contract numbers 4000145189 and 4000147286. 
\end{acknowledgements}


\appendix
\section{Radial filters}
\label{Sect:A}

For display purposes, the observed radial fall-off of the intensities above the solar limb is suppressed using radial filters. The Wideband data were divided by the \citet{Baumbach37} profile of the $K+F$ corona:
\begin{equation}
    K+F = 0.0532 (r/R_\odot)^{-2.5} + 1.425 (r/R_\odot)^{-7} +2.565(r/R_\odot)^{-17}\,
    \label{Eq:Baumbach}
\end{equation}
which works well even at larger heights, where the contribution of the F-corona is non-negligible. For emission lines of \ion{Fe}{14}, \ion{He}{1} D$_3$, and the EUV filtergrams, we multiplied the data by the factor $(r/R_\odot)^{5}$, which reflects the scaling of emission lines with $n_\mathrm{e}^2$, and produces reasonably flat intensity profiles (Figure \ref{Fig:1}a and \ref{Fig:2}). Here, $r$ is the radial distance, $R_\odot$ the solar radius, and $n_\mathrm{e}$ the electron density.

%
\begin{sidewaysfigure}
     \centering     
    \includegraphics[width=4.250cm,viewport= 0 28 245 248,clip]{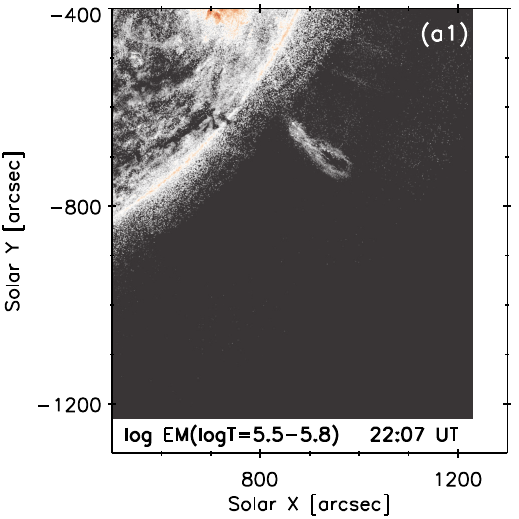}
    \includegraphics[width=3.378cm,viewport=50 28 245 248,clip]{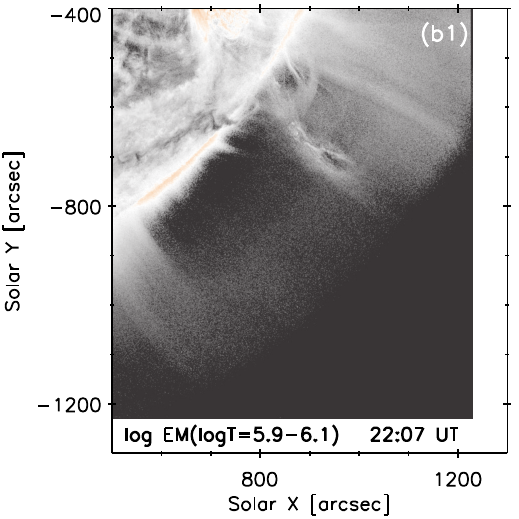}
    \includegraphics[width=3.378cm,viewport=50 28 245 248,clip]{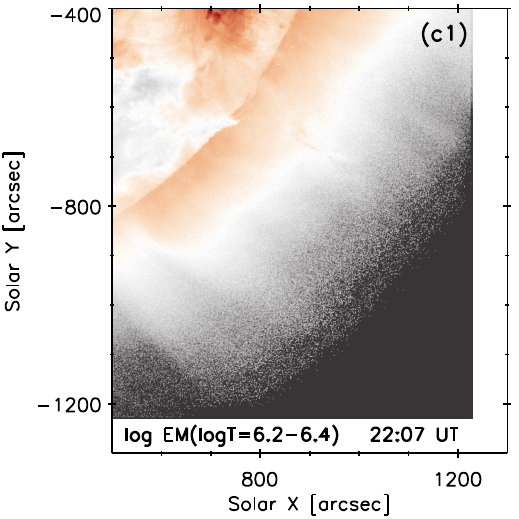}
    \includegraphics[width=3.378cm,viewport=50 28 245 248,clip]{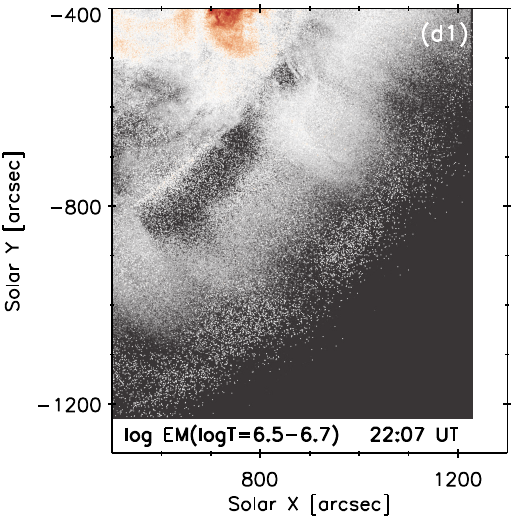}
    \includegraphics[width=3.378cm,viewport=50 28 245 248,clip]{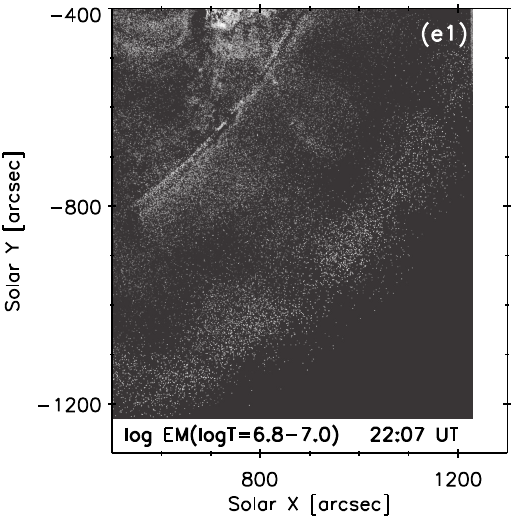}
    \includegraphics[width=3.378cm,viewport=50 28 245 248,clip]{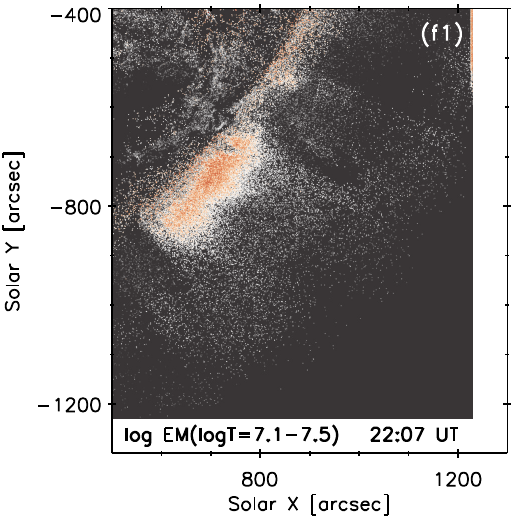}
    \includegraphics[width=4.250cm,viewport= 0 28 245 248,clip]{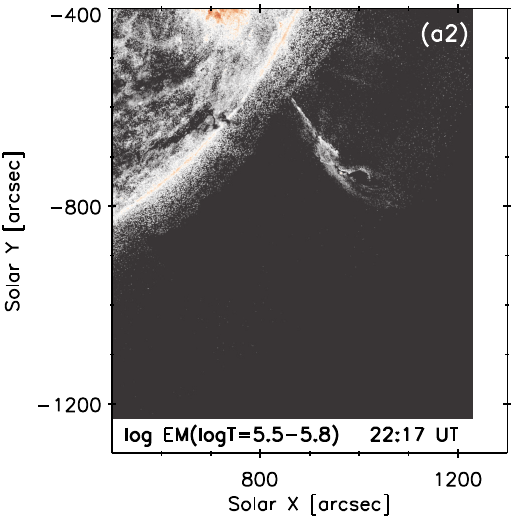}
    \includegraphics[width=3.378cm,viewport=50 28 245 248,clip]{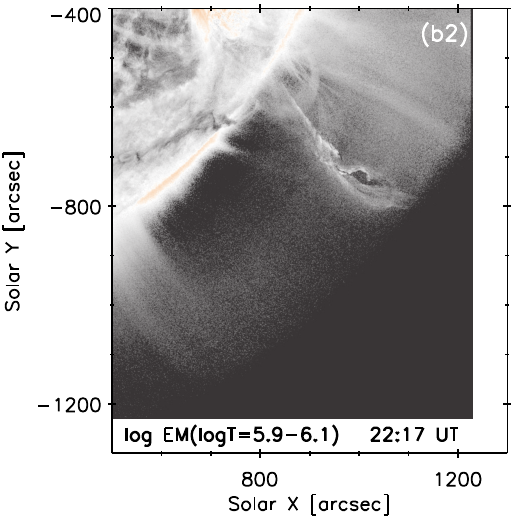}
    \includegraphics[width=3.378cm,viewport=50 28 245 248,clip]{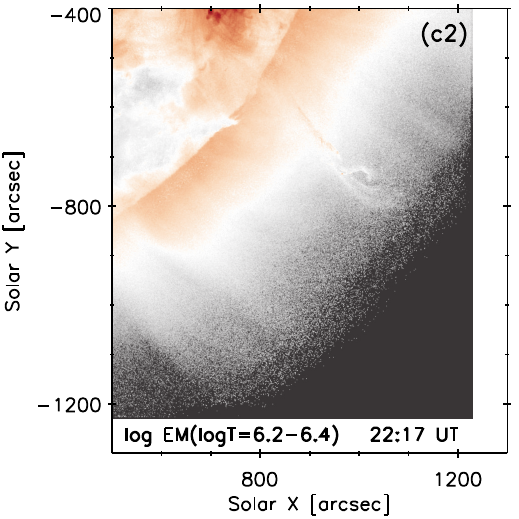}
    \includegraphics[width=3.378cm,viewport=50 28 245 248,clip]{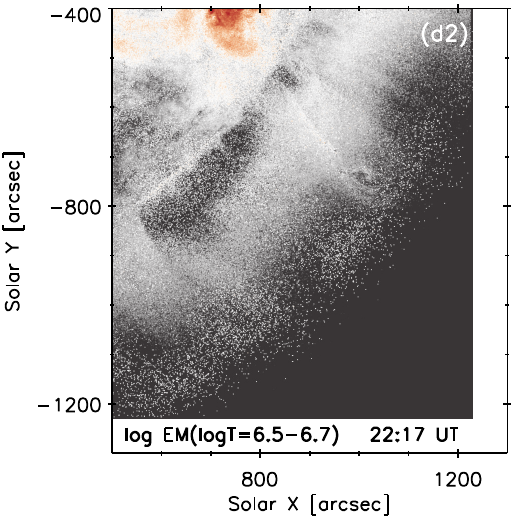}
    \includegraphics[width=3.378cm,viewport=50 28 245 248,clip]{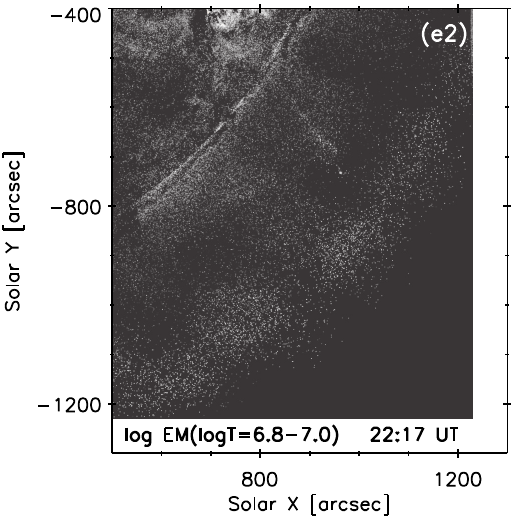}
    \includegraphics[width=3.378cm,viewport=50 28 245 248,clip]{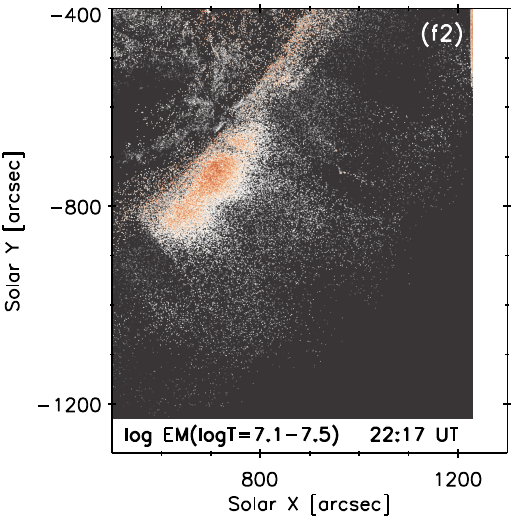}
    \includegraphics[width=4.250cm,viewport= 0  0 245 248,clip]{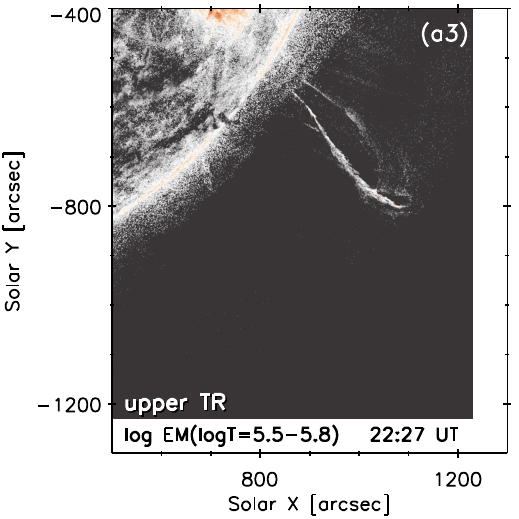}
    \includegraphics[width=3.378cm,viewport=50  0 245 248,clip]{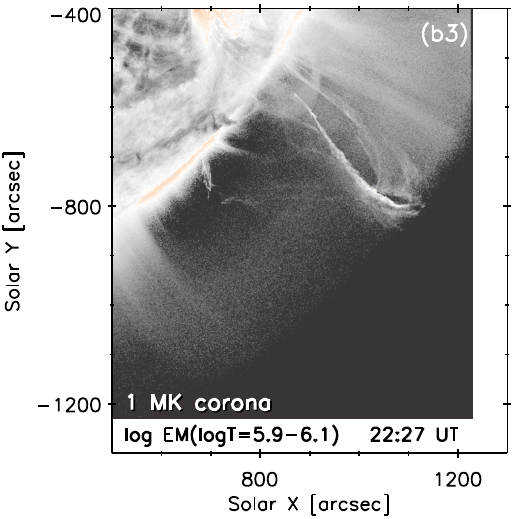}
    \includegraphics[width=3.378cm,viewport=50  0 245 248,clip]{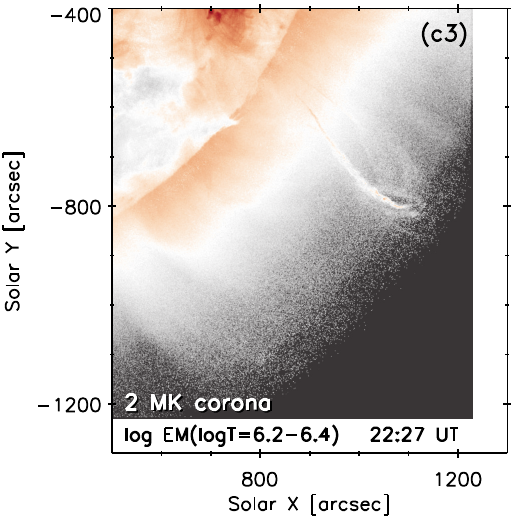}
    \includegraphics[width=3.378cm,viewport=50  0 245 248,clip]{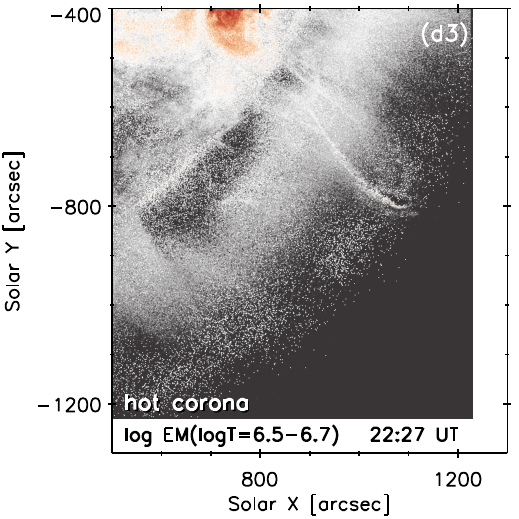}
    \includegraphics[width=3.378cm,viewport=50  0 245 248,clip]{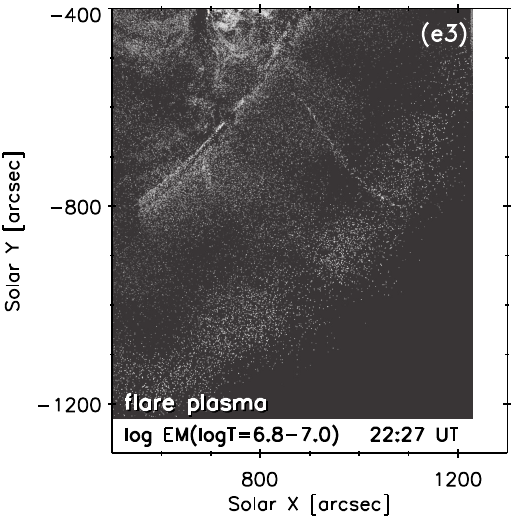}
    \includegraphics[width=3.378cm,viewport=50  0 245 248,clip]{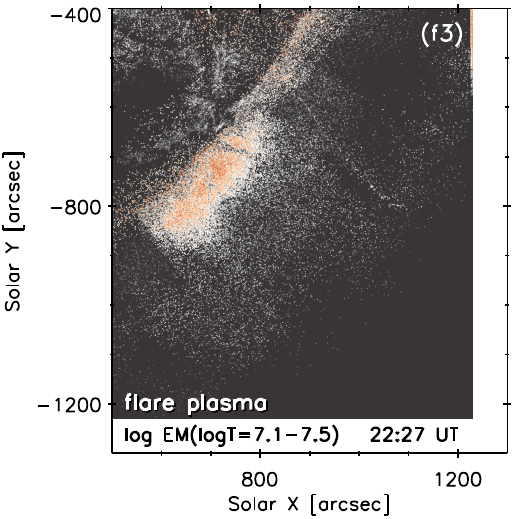}
    \includegraphics[width=10.60cm,viewport= 0  0 495 56,clip]{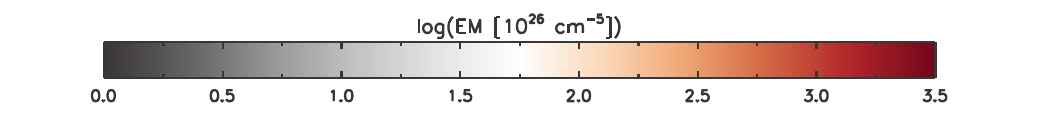}
 \caption{Emission measure derived from SDO/AIA observations for three times, 22:07, 22:17, and 22:27 UT, corresponding to rows 1--3 of Figure \ref{Fig:2}. The EM is plotted in log scale and summed over several temperature bins. See text for details.
  }
  \label{Fig:B}
\end{sidewaysfigure}
%
\section{Differential emission measures from SDO/AIA}
\label{Sect:B}

To verify the existence of the prominence-related \ion{Fe}{14} emission, we reconstructed the DEM using the AIA data. The AIA data were first deconvolved to remove the stray light that is often strongest near the limb \citep[see Figure 20-21 in][]{Hofmeister25}. This operation increases the contrast of all structures including the prominence, but also increases noise. The DEM reconstruction was then performed using the well-known method of \citet{Cheung15} at three different times, 22:07, 22:17, and 22:27\,UT, corresponding to Proba-3/ASPIICS observations in the \ion{Fe}{14} channel (Figure \ref{Fig:2}). The DEM was reconstructed in temperature bins of \logt\,=\,5.5--7.5 with a step of 0.1. The results of the inversion are shown in Figure \ref{Fig:B}, where we plot a matrix of emission measure (EM) integrated over different temperature intervals:
\begin{itemize}
    \item \logt\,=\,5.5--5.8, corresponding to the upper transition region,
    \item \logt\,=\,5.9--6.1, corresponding roughly to the 1\,MK corona,
    \item \logt\,=\,6.2--6.4, corresponding roughly to the 2\,MK corona, and the peak of the formation of the \ion{Fe}{14} lines, which occurs at log$(T_\mathrm{max}$\,[K])\,=\,6.3,
    \item \logt\,=\,6.5--6.7, corresponding to the "hot" corona,
    \item \logt\,=\,6.8--7.0, and
    \item \logt\,=\,7.1--7.5, both corresponding to flare plasma. 
\end{itemize}

Figure \ref{Fig:B} shows that while the prominence is well-visible in the upper TR temperatures from the start (panels a1--a3), its contrast at 1\,MK (panels b1--b3) and 2\,MK (panels c1--c3) increases with time. Especially at around 2\,MK, the prominence ``eye of the needle'' is well visible above the background corona at 22:27\,UT (panel c3), where its EM is the highest. The prominence plasma also becomes discernible at even hotter temperatures (panel d3). These results indicate that the \ion{Fe}{14} emission indeed occurs from these parts of the prominence, which correspond to the inner branches (Section \ref{Sect:Evolution}--\ref{Sect:Fe14}).

We find very little plasma to be present at flare temperatures; that is, above \logt\,=\,6.8. While the DEM indicates some contribution within the surrounding corona at temperatures of \logt\,=\,7.1 and higher (panels f1--f3), this secondary peak only reaches less than about 10\% of the primary peak at coronal temperatures, and the reconstruction is noisy. Since we could not identify presence of flare loop arcade at this location, we regard the presence of this noisy high-temperature peak as spurious and an artefact of the method. 

The DEM reconstruction confirms that the AIA 211\,\AA~signal has a strong contribution from the \ion{Fe}{14} 211.3\,\AA~line. Based on the DEM, we estimated it to be about 39\% in the brightest part of the Eye of the needle at 22:27\,UT. These results also mean that coronal lines such as \ion{Fe}{14}, along with \ion{Fe}{12} (Section \ref{Sect:Inflows}) are appropriate for detecting heating in an erupting prominence at these heights in the solar corona.

\end{document}